\documentclass[aps,pre,reprint,superscriptaddress]{revtex4-2}
\usepackage{amsmath}
\usepackage{graphicx}
\usepackage{booktabs}
\usepackage{siunitx}
\usepackage[version=4]{mhchem}
\usepackage{amssymb}

\renewcommand{\vec}[1]{\boldsymbol{#1}}
\newcommand{\mat}[1]{\boldsymbol{#1}}
\newcommand{\norm}[1]{\lVert #1 \rVert}
\newcommand{\dotp}[2]{\vec{#1} \cdot  \vec{#2}}

\begin{document}

\title{Reciprocity-Preserving Generalization of the Cercignani-Lampis Gas-Surface Scattering Model for High-Velocity Flows}

\author{Pedro D.C. Jorge}
\email{pedrodinis.caseirojorge@colorado.edu} 
\affiliation{Ann and H.J. Smead Department of Aerospace Engineering Sciences, University of Colorado, Boulder, Colorado 80303, United States}

\author{Timothy K. Minton}
\affiliation{Ann and H.J. Smead Department of Aerospace Engineering Sciences, University of Colorado, Boulder, Colorado 80303, United States}

\begin{abstract}
Modeling of the interaction of gases with surfaces is important for several rarefied flows. However, existing gas-surface scattering models have important limitations in describing the scattering of high-velocity molecules from surfaces. This work proposes a gas-surface scattering model that addresses these limitations. The model is derived by generalizing the Cercignani-Lampis (CL) gas-surface scattering kernel to account for coupling between different velocity components and for non-deterministic accommodation coefficients. The new coupled Cercignani-Lampis (CCL) model is substantially more flexible than the CL model while still satisfying the physical constraints of reciprocity and normalization. The model can be easily implemented in Monte Carlo calculations at a modest increase in computational cost compared to the CL model. We evaluated the capability of the CCL model to fit  molecular beam-surface scattering data for \qty{5}{\electronvolt} \ce{O} atoms scattered from a smooth amorphous \ce{SiO2} surface and for  low- and high-energy \ce{Xe} atoms scattered from a \ce{Pt(111)} surface. The model showed good agreement for the high-energy O-atom data, but exhibited limitations in reproducing low- and high-energy \ce{Xe} scattering with a single set of model parameters. Although further improvements are required to describe gas-surface scattering over a broad range of incident energies, the CCL model proposed here is expected to improve estimates of the aerodynamic forces acting on high-altitude spacecraft.

\end{abstract}

\maketitle 

\section{Introduction}

In low-pressure gas flows or in flows confined to nanoscale geometries, the distance between successive gas-phase collisions can substantially exceed the characteristic length of the system. Under these rarefied conditions, collisions with solid surfaces are significantly more frequent than gas-phase collisions and the flow dynamics are dictated by gas-surface collisions.  An accurate description of the scattering of gas molecules on solid surfaces is therefore foundational to the understanding of rarefied gas flows, such as those occurring in vacuum technology, nano/microscale electro-mechanical systems, and spacecraft operating in rarefied environments. The interaction of particles and surfaces determines the exchange of mass, momentum, and energy which govern important macroscopic observables such the flow rate through channels,  the heat transfer in nano/microscale electro-mechanical systems and the forces and heat fluxes on spacecraft surfaces. 

The first model of the gas-surface scattering process was proposed by James Clerk Maxwell one to model measurements of gas viscosity in rarefied flows~\cite{goodman_dynamics_2012}. The model describes scattering as a linear combination of specular and diffuse scattering, with a single parameter, the so-called accommodation coefficient, functioning as a weight which prescribes the probability of each scattering mechanism.  Owing to its simplicity and ease of interpretation, the Maxwell model is still widely used today in Monte Carlo simulations~\cite{jiang_aerodynamic_2023,pessina_intake_2026}. However, the description of scattering as a linear combination of specular and diffuse scattering is inconsistent with   molecular beam-surface scattering measurements where  lobular angular flux distributions are observed. 

Since Maxwell's pioneering work, numerous gas-surface scattering models have been proposed. These include physical models derived from physical descriptions of the gas-surface interaction such as the hard- and soft-cube models~\cite{logan_simple_1966,logan_classical_1968}, or from kinetic equations of gas molecules colliding with phonons and interacting with the potential field of the surface~\cite{aoki_boundary_2022}. Models of this type typically face a trade-off. Those that satisfy fundamental physical constraints  such as the preservation of thermodynamic equilibrium or microscopic reversibility (reciprocity), generally fail to reproduce scattering dynamics observed in molecular beam-surface scattering experiments, while those that capture some of these measurements often violate one or more of these constraints. By alternative, data-based models rely on using high-fidelity molecular dynamics simulations to construct gas-surface scattering models, using techniques such as the distribution element tree method~\cite{andric_data-based_2019}, neural networks~\cite{mohammad_nejad_modeling_2021}, or conditional variational autoencoders~\cite{schutte_machine_2025,schutte_conditional_2026-1}. While such models can reproduce the scattering behavior of the system to which they were trained on, they inherit the limitations of the training data.  Molecular dynamics simulations are computationally expensive, their accuracy depends on interatomic potentials that are often uncertain for gas-surface pairs of interest, and the resulting kernels often do not strictly satisfy important physical constraints such as reciprocity.

Mathematical gas-surface scattering models have also been proposed and have seen widespread use. These  models prescribe the probability of a molecule being scattered with velocity $\vec{\xi}$ provided it struck the surface with velocity $\vec{\xi'}$. The parameters of these models are phenomenological and commonly determined by fitting data from molecular beam-surface scattering experiments or macroscopic data such as drag coefficients or the flow rate through channels. Importantly, these models can reproduce the lobular distribution observed in molecular beam-surface scattering experiments. One of the most widely adopted mathematical models has been the Cercignani-Lampis (CL)  model~\cite{cercignani_kinetic_1971}. The CL model can reproduce lobular distributions while guaranteeing desirable physical properties such as the preservation of thermodynamic equilibrium and the satisfaction of the reciprocity condition. The CL model has been used to study various rarefied flows, including in predictions of flow fields and mass flow rates inside microchannels~\cite{sazhin_impact_2010,pantazis_gas-surface_2011} and other vacuum components~\cite{sharipov_influence_2015}, as well as studies of thermal transpiration~\cite{wang_thermal_2020} and thermophoresis~\cite{kalempa_drag_2020}. 

The CL model was extended by Lord to account for diffuse scattering with incomplete accommodation and for accommodation of vibrational energy of diatomic molecules~\cite{lord_extensions_1991}, and later to account for partially diffuse scattering and the use of the anharmonic model for vibrational energy exchange~\cite{lord_further_1995}. In these works, Lord  proposed a numerical implementation of the model to be used in Monte Carlo simulations, following which the model became widely known as the Cercignani-Lampis-Lord (CLL) model. Throughout this paper we will refer to the model proposed by Cercignani and Lampis as the CL model to distinguish it from the model extensions proposed by Lord.  Other extensions of the CL model blend it with a diffuse scattering model~\cite{yamamoto_scattering_2007}, with the fraction of diffuse scattered particles  correlated with surface roughness~\cite{chen_impact_2024} or adsorbate coverage~\cite{chen_impact_2023}.  Additionally, the CL model has been extended to account for the coupling between internal degrees of freedom and translational energy modes~\cite{hossein_gorji_gas-surface_2014}. These model extensions maintain the desirable physical properties of the CL model intact and have been successful in their application. However, they do not tackle deficiencies in the CL model in reproducing high-velocity scattering dynamics~\cite{jorge_modeling_2025,chen_structural_2027}, relevant for hypersonic flows, the aerodynamics of satellites, and the performance of their onboard instruments. 

Several modifications of the CL model have specifically targeted high-velocity scattering dynamics, including scaling coefficients for the thermal velocity ~\cite{minton_utility_2021,deng_modified_2022,deng_advancing_2025}, and diffuse-CL hybrid models with posterior scaling of the velocity components~\cite{appar_gas-surface_2026}. However, these model extensions violate the desirable physical constraints of the CL kernel and can result in unphysical behavior, such as the failure to preserve thermodynamic equilibrium or in molecules being scattered with significantly larger energies than their incident energy~\cite{jorge_modeling_2025}. An alternative approach has been to couple the CL model to physical models, by coupling it to a stochastic description of a rough surface in a so-called ``washboard'' model~\cite{liang_physical-based_2018}. Although the approach has been applied to reproduce high-velocity scattering dynamics with some success~\cite{anton_wave_2025, jorge_modeling_2025}, comparison with molecular beam-surface scattering experiments has shown that the model fails to accurately capture the measured scattering dynamics for high-velocity beams with a constant incident energy but different incident angles~\cite{jorge_modeling_2025}. Comparison with high-velocity molecular beam-surface scattering experiments on rough surfaces of known morphology has shown that the roughness of the stochastic surface depends both on the surface topography and the corrugation of the gas-surface interaction potential,  i.e., a considerably rough surface needs to be used in the model to reproduce high-velocity scattering even if the surface is smooth~\cite{jorge_inelastic_2026}. These results highlight  deficiencies of the CL model both as a standalone model for high-velocity scattering from smooth surfaces and as a local-collision model to describe collisions with individual local regions of a rough surface. Therefore, there is a need for gas-surface scattering models that satisfy important physical constraints and which are applicable to high-velocity flows. 

The objective of this work was to develop an extension of the CL model which accurately describes high-velocity gas-surface scattering. To achieve this, we revisited the derivation of the CL model and identified  restrictive assumptions which conflict with experimental observations of high-velocity gas-surface scattering dynamics. We then proposed a generalized CL model that is not constrained by these restrictive assumptions but that still satisfies the physical constraint of reciprocity. The generalized model requires four additional parameters and incurs only a moderate increase  in computational cost. The performance of the model was evaluated with molecular beam-surface scattering data for 5 eV \ce{O} atoms scattering from a smooth amorphous \ce{SiO2} surface,  and with similar data for \ce{Xe} scattering from \ce{Pt(111)} with a range of incident angles and incident beam energies spanning thermal to hyperthermal energies. 

The paper is organized as follows: Section~\ref{sec:kinetic_boundary} discusses boundary conditions for kinetic problems, highlighting important physical conditions that a kinetic boundary condition needs to satisfy, and describes the CL model.  Section~\ref{sec:CCL_model} details the derivation of the CCL model while Section~\ref{sec:implem_verif} describes its numerical implementation and verification. Section~\ref{sec:comparison_MBEAM} assesses the capability of the model to fit molecular beam-surface scattering data for 5 eV \ce{O} atoms scattering from an amorphous smooth \ce{SiO2} surface and for \ce{Xe} scattering from \ce{Pt(111)}. Section~\ref{sec:conclusions} summarizes the main findings of this work and their implications.


\section{Kinetic Boundary Conditions and the Cercignani-Lampis Kernel}\label{sec:kinetic_boundary}

The gas-surface scattering problem concerns finding an appropriate form for the scattering kernel $K(\vec{\xi'} \rightarrow \vec{\xi})$, which relates the incident velocity distribution, $f({\vec{\xi'}})$, and scattered velocity distribution, $f(\vec{\xi})$, at a surface with normal $\vec{n}$. This relation is expressed by an integral operator $\mathcal{K}$ defined as
\begin{equation}{\label{eq:basic_BC}}
\xi_n f(\vec{\xi}) = (\mathcal{K}f)(\vec{\xi}) =  \int_{\dotp{\xi'}{n} < 0} K(\vec{\xi'} \rightarrow \vec{\xi}) \norm{\dotp{\xi'}{n}} f(\vec{\xi'}) d\vec{\xi'},
\end{equation} 
where  $\xi_n = \norm{\dotp{\xi}{n}}$ and $K(\vec{\xi'} \rightarrow \vec{\xi})$ represents the conditional probability that a particle impinging with velocity $\vec{\xi'}$ is scattered with velocity $\vec{\xi}$.  Section~\ref{sec:Kernel_constraints} details the physical constraints that a scattering kernel should satisfy to be physically admissible. Section~\ref{sec:CL_Kernel}  describes the Cercignani-Lampis scattering kernel, which satisfies these physical constraints and is the basis of the kernel proposed in this work.

\subsection{Fundamental Scattering Kernel Constraints}\label{sec:Kernel_constraints}

Cercignani and Lampis~\cite{cercignani_kinetic_1971} and, independently, Kuščher~\cite{kuscher_reciprocity_1971} established the conditions for the physical and mathematical admissibility of scattering kernels. First, as a conditional probability density, the kernel must not take negative values, which imposes
\begin{equation}\label{eq:non-neg}
K(\vec{\xi'} \rightarrow \vec{\xi}) \geq 0.
\end{equation}
Second, assuming no permanent adsorption, all incident molecules must be scattered back into the gas phase yielding the normalization condition
\begin{equation}\label{eq:normalization}
\int_{\xi_n > 0} K(\vec{\xi'} \rightarrow \vec{\xi}) \, d\vec{\xi} = 1 \quad (\dotp{\xi'}{n} < 0).
\end{equation}
Third, if the wall is in equilibrium at temperature $T_w$, and is not disturbed by the impinging gas, time-reversal symmetry of the scattering process imposes the reciprocity relation
\begin{equation}\label{eq:reciprocity}
\xi_n' \, f_0(\vec{\xi'}) K(\vec{\xi'} \rightarrow \vec{\xi})  = \xi_n \, f_0(\vec{\xi}) K(-\vec{\xi} \rightarrow -\vec{\xi'}).
\end{equation}
Here, $f_0(\vec{\xi})$ denotes the Maxwell-Boltzmann distribution of gas velocities at the wall temperature and $\xi_\text{mp} = \sqrt{\frac{2 k_B T_w}{m_{gas}}}$ is the most probable speed in equilibrium at the wall temperature. In this paper, we will neglect chemical reactions as well as changes in internal states of the gas molecules resulting from gas-surface collisions. Therefore, arguments of $K(\vec{\xi'} \rightarrow \vec{\xi})$ related to internal states and chemical species were omitted. References~\cite{kuscher_reciprocity_1971,cercignani_boltzmann_1988,lord_extensions_1991, lord_further_1995,hossein_gorji_gas-surface_2014} detail how these phenomena can be included in the scattering kernel.  

Satisfaction of the scattering kernel constraints described above leads the kernel to respect several desirable physical properties of the scattering process. First, the reciprocity condition can be interpreted as an equality of a joint distribution for the equilibrium fluxes 
\begin{equation}\label{eq:reciprocity_joint}
P(\vec{\xi},\vec{\xi'}) = \xi'_n f_0(\vec{\xi'}) K(\vec{\xi'} \rightarrow \vec{\xi}) = P(-\vec{\xi},-\vec{\xi'}).
\end{equation}
Equation~\eqref{eq:reciprocity_joint} states that for a gas in thermal equilibrium with the wall, the number of molecules scattered from velocity $\vec{\xi'}$ to $\vec{\xi}$ is equal to the number of molecules scattered from velocity $-\vec{\xi}$ to $-\vec{\xi'}$ \cite{cercignani_boltzmann_1988}. An immediate consequence of the previous interpretation is that of equilibrium preservation, i.e., molecules impinging on a surface with a Maxwellian distribution, preserve this velocity distribution upon scattering from a wall at the same temperature~\cite{kuscher_reciprocity_1971}. Importantly, Darrozes and Guiaraud proved that a scattering kernel satisfying  non-negativity, Eq.~\eqref{eq:non-neg}, normalization, Eq.~\eqref{eq:normalization},  and equilibrium preservation satisfies the second law of thermodynamics~\cite{cercignani_boltzmann_1988,cercignani_kinetic_1971}.

While reciprocity implies equilibrium preservation, the latter is a weaker constraint on gas-surface scattering kernels.  Indeed,  because reciprocity relies solely on time-reversal symmetry and surface equilibrium, it applies also to non-equilibrium gases as it has been verified experimentally for collimated Ar and Ne beams scattering from epitaxially grown \ce{Ag(111)} crystals~\cite{miller_direct_1971}.  Rearrangement of Eq.~\eqref{eq:reciprocity}  yields 
\begin{equation}\label{eq:reciprocity_inv}
 \frac{K(\vec{\xi'} \rightarrow \vec{\xi})}{K(-\vec{\xi} \rightarrow -\vec{\xi'})}  = \frac{ \xi_n \, f_0(\vec{\xi})}{\xi'_n \, f_0(\vec{\xi'})},
\end{equation}
which dictates the ratio of probabilities of the forward and reverse trajectories for all physically admissible $(\vec{\xi'},\vec{\xi})$ pairs. For example, for an incident beam with speed $\norm{\vec{\xi}'} \gg \xi_\text{mp}$, the ratio $\frac{  f_0(\vec{\xi})}{f_0(\vec{\xi'})}$ in Eq.~\eqref{eq:reciprocity_inv} dictates that the probability of energy loss is significantly higher than that of energy gain. Thus, while equilibrium preservation is a constraint on the  response of the kernel to a steady state, reciprocity is applicable to non-equilibrium conditions and constrains the response of the kernel to both high- and low-velocity gas states, as well as the transient path to equilibrium. Thus, finding kernels which satisfy Eq.~\eqref{eq:reciprocity} is a significant restriction on the space of admissible scattering kernels~\cite{kuscher_reciprocity_1971,cercignani_kinetic_1971}.

\subsection{The Cercignani-Lampis scattering kernel: Derivation and Limitations}\label{sec:CL_Kernel}

The first scattering kernel that was constructed to satisfy the constraints imposed by Eqs~\eqref{eq:non-neg}-\eqref{eq:reciprocity} was proposed by Cercignani and Lampis in 1971~\cite{cercignani_kinetic_1971}. Here, we briefly recall the model derivation in order to build on it and generalize it in Section~\ref{sec:CCL_model}. Following the original derivation~\cite{cercignani_kinetic_1971}, we introduce the normalized 3-D velocity vector, $\vec{c} = \vec{\xi}/v_{mp} = \vec{\xi} / \sqrt{\frac{2 k_B T_w}{m_{gas}}}$, and a normalized  scattering kernel $H(\vec{c},\vec{c'})$ 
\begin{equation}
    H(\vec{c},\vec{c'}) = \frac{K(-\vec{c'} \rightarrow \vec{c})}{f_0(\vec{c})c_n}, \quad (c'_n > 0, c_n > 0).
\end{equation}
With this change of variables, both $\vec{c'}$ and $\vec{c}$ live in the same half-space $(c'_n > 0, \, c_n > 0)$. We introduce a measure $\mu(\vec{c})$ on the half-space $c_n > 0$, defined by
\begin{equation}
d\mu = f_0(\vec{c})c_n d\vec{c},   
\end{equation}
and a normalized form of the Maxwell-Boltzmann distribution $f_0(\vec{c}) = \frac{2}{\pi} \exp(-c^2)$ such that the normalization condition becomes
\begin{equation}
\int_{c_n > 0} H(\vec{c}.\vec{c'}) d\mu =1,
\end{equation}
and the reciprocity conditions reads
\begin{equation}
    H(\vec{c},\vec{c'}) = H(\vec{c'},\vec{c}).
\end{equation}
Thus, in normalized variables, reciprocity imposes that  $H(\vec{c},\vec{c'})$ is symmetric in its arguments. The kernel $H(\vec{c},\vec{c'})$ links the marginals to the joint equilibrium flux distribution as 
\begin{equation}
    P(\vec{c},\vec{c}') = H(\vec{c},\vec{c}') c'_n c_n f_0(\vec{c'})f_0(\vec{c}) \quad \, (c'_n > 0, c_n > 0),
\end{equation}
showing that $P(\vec{c},\vec{c}')$  and $H(\vec{c},\vec{c}')$ differ only by a factor $c'_n c_n  f_0(\vec{c'})f_0(\vec{c})$. 

For the tangential components, using a bivariate Gaussian distribution as the joint equilibrium flux distribution immediately satisfies the scattering kernel constraints detailed in Section~\ref{sec:Kernel_constraints}. Cercignani and Lampis proved  that the most general normalized kernel whose exponent is a second order polynomial in the components of $\vec{c_t}$ and $\vec{c'_t}$ is \cite{cercignani_kinetic_1971} 
\begin{equation}\label{eq:H_CL_tangential}
\begin{split}
H(\vec{c_t},\vec{c'_t})
= \frac{1}{\alpha_t}
\exp\Bigg[
&- \frac{1-\alpha_t}{\alpha_t}
\left({c_t}^2 + {c'_t}^2\right) \\
&+ \frac{2\sqrt{1-\alpha_t}}{\alpha_t}
\dotp{c'_t}{c_t}
\Bigg].
\end{split}
\end{equation}

Fulfilling the scattering kernel constraints is more challenging for the normal  component than for the tangential component of velocity. The equilibrium marginal of the normal velocity component is Rayleigh distributed, i.e., $\propto c_n f_0(c_n)$, instead of Gaussian distributed. Notably, a Rayleigh distribution arises as the length of a random vector whose coordinates, $(c_{n1},c_{n2})$, are independent, zero-mean Gaussian variables. Thus, Cercignani and Lampis were able to preserve the Gaussian kernel,  by mapping the physical normal velocity component, $c_n$, to the radial coordinate of a fictitious 2D vector
$\vec{c^*_n} = (c_n \cos{\psi},c_n \sin{\psi}) = (c_{n1},c_{n2})$, where $\psi = \arctan(c_{n2},c_{n1})$ is a uniformly distributed random phase such that $c_n = \norm{\vec{c^*_n}} = \sqrt{c_{n1}^2+c_{n2}^2}$~\cite{cercignani_kinetic_1971}.  The fictitious normal components $c_{n1}$ and $c_{n2}$ can then be treated in the same manner as the tangential components using a second order polynomial in the exponent as
\begin{equation}\label{eq:H_CL_normal_phase}
\begin{split}
H({c_{n}},{c'_{n}},\psi,\psi') = \frac{1}{\alpha_n} \exp \biggl[ &- \frac{1-\alpha_n}{\alpha_n}({c_{n}}^2 + {c'_{n}}^2) \\
&+ \frac{2\sqrt{1-\alpha_n}}{\alpha_n} {c'_{n}}{c_{n} \cos(\Delta \psi)} \biggr].
\end{split}
\end{equation}
Here, $\Delta \psi = \psi-\psi'$ and the normalized kernel depends only on the difference in fictitious phases. Integration over the phase difference yields the Bessel function, $I_0$, appearing in the CL kernel for the normal velocity component
\begin{equation}\label{eq:H_CL_normal}
\begin{split}
H({c_{n}},{c'_{n}}) = &\frac{1}{\alpha_n} \exp\left[ - \frac{1-\alpha_n}{\alpha_n}({c_{n}}^2 + {c'_{n}}^2)\right] \\ 
& \times I_0 \left[ c'_{n}c_{n} \frac{2\sqrt{1-\alpha_n}}{\alpha_n}\right].
\end{split}
\end{equation}

The preceding derivation shows that the formulation of the CL kernel is intrinsically linked to the use of a bivariate Gaussian distribution to relate each of the incident and scattered velocity components in $P(\vec{c},\vec{c}')$. While the use of this distribution in a scattering kernel allows strict satisfaction of the scattering kernel constraints, it results in major modeling limitations, particularly for high-velocity gas flows. First, each velocity component $i$ is modeled as independent of the other velocity components, i.e., $$K(\vec{c'}\rightarrow\vec{c}) = \prod_{i \in \{ n, t1, t2 \}} K(c'_i \rightarrow c_i).$$
For molecules scattering at hyperthermal energies, independence of velocity components is not generally justified. For example, high in-plane velocity components $c'_{t1}$ and $c'_{n}$ can result in large out-of-plane tangential velocity, $c_{t2}$, even if $c_{t2}' = 0$. A similar argument can be made for the mixing of normal and tangential velocities. For example, a fraction of the energy of a beam perfectly aligned with the surface normal ($c_{t1}' = c_{t2}' = 0$) can be redirected into $c_{t1}$ and $c_{t2}$. 

The second modeling limitation concerns the variance of each scattered velocity (fictitious) component,  given by $ \operatorname{Var} (c_i \mid \alpha_i) = \frac{\alpha_i}{2}$. Because, $\alpha_i \leq 1 $, the variance is bounded above by $1/2$. For thermal velocities ($c_i =\mathcal{O}(1)$), the variance and mean value of the scattered velocity can be of the same order of magnitude when energy accommodation is incomplete, i.e., $\operatorname{Var} (c_i \mid \alpha_i) \approx \langle c_i\rangle$. However, for hyperthermal velocities and incomplete accommodation,   $\operatorname{Var} (c_i \mid \alpha_i) \ll \langle c_i \rangle $. Thus, the distribution of $c_i$ becomes extremely narrow which results in extremely narrow angular flux distribution lobes~\cite{jorge_modeling_2025}. Lifting these limitations was the primary motivation for the generalization proposed in the following sections.

\section{Generalization of the Cercignani-Lampis scattering kernel}\label{sec:CCL_model}
In this section, we propose a generalization of the CL kernel that tackles limitations of the original kernel in modeling high-velocity flows. In Section~\ref{sec:acc_latent}, the limited variance of the scattered speed and velocity components was addressed by treating accommodation coefficients as random variables, as suggested by Cercignani~\cite{cercignani_boltzmann_1988}. Section~\ref{sec:matrix_formalism}, details a modification of the CL kernel through the coupling of velocity components using a matrix formalism.  Finally, Section~\ref{subsec:model_def} details and motivates our choice of model parameters.  

\subsection{Accommodation coefficients as random variables}\label{sec:acc_latent}

In the original CL kernel, the variance of the scattered velocity components is $ \operatorname{Var} (c_i \mid \alpha_i) = \frac{\alpha_i}{2}$, and is thus bounded above by $1/2$. This bound is valid if the accommodation coefficients $\alpha_n$ and $\alpha_t$ are constants. However, treating these coefficients as random variables was suggested by Cercignani in 1988, who framed the approach as a continuous linear combination of kernels with different values of $\alpha_t$ and $\alpha_n$~\cite{cercignani_boltzmann_1988}. Despite being proposed nearly four decades ago, to the best of our knowledge, this approach has never been implemented. Importantly, this approach allows for an increase in variance in the scattered  velocity components higher than the limit of the original CL kernel.

Consider the CL kernel for the tangential velocity component
$$K(c_{ti}' \rightarrow c_{ti}) = \frac{1}{\sqrt{\pi \alpha_t }} \exp\left( - \frac{(c_{ti} - \sqrt{1-\alpha_t}c_{ti}')^2}{\alpha_t} \right).$$ 
If $\alpha_t$ is distributed according to a valid probability density function, $p(\alpha_t \mid \vec{\lambda})$, where $\vec{\lambda}$ are the distribution parameters, then the resulting kernel satisfies normalization and reciprocity~\cite{cercignani_boltzmann_1988}.the resulting kernel is
\begin{equation}
    \begin{split}
    K(c_{ti}' \rightarrow c_{ti}) =   \frac{1}{\sqrt{\pi \alpha_t }} \int_0^1  & \exp\left( - \frac{(c_{ti} - \sqrt{1-\alpha_t}c_{ti}')^2}{\alpha_t} \right) \\ 
    & \times p(\alpha_t \mid \vec{\lambda} ) d\alpha_t,
    \end{split}
\end{equation}
and it satisfies normalization and reciprocity~\cite{cercignani_boltzmann_1988}.

The variance of the scattered velocity can be calculated based on the law of total variance as
$$\operatorname{Var}(c_{ti}) = \mathbb{E}[\operatorname{Var}(c_{ti} \mid \alpha_t)] + \operatorname{Var}(\mathbb{E}[c_{ti} \mid \alpha_t]).$$
We know $\operatorname{Var} (c_{ti} \mid \alpha_t) = \frac{\alpha_t}{2}$. Additionally, the expected value of the scattered velocity is $\mathbb{E}[c_{ti}|\alpha_t] = \sqrt{1-\alpha_t}c_{ti}'$ such that the variance of the expected value  $\operatorname{Var}(\sqrt{1-\alpha_t}c_{ti}') = c_{ti}'^2 \operatorname{Var}(\sqrt{1-\alpha_t})$. Therefore, the total variance reads
$$\operatorname{Var}(c_{ti}) = \frac{\mathbb{E}[\alpha_t]}{2} + c_{ti}'^2 \operatorname{Var}(\sqrt{1-\alpha_t}).$$
A similar approach can be applied to the normal component of velocity leading to a similar conclusion. Thus, treating $\alpha_i$ as a random variable causes the variance of the scattered velocity to depend quadratically on the incident velocity. This property is highly desirable because it addresses the limited variance of the standard CL kernel, which we identified as a limitation in Section~\ref{sec:CL_Kernel}. 

\subsection{Velocity component coupling through a matrix formalism}\label{sec:matrix_formalism}
In Section~\ref{sec:CL_Kernel}, we identified that the original CL kernel treats velocity components as independent, and justified why this approach results in limitations for hyperthermal scattering. Here, we propose a generalization of the kernel, which enables coupling of different velocity components.  First, note that in Eqs.~\eqref{eq:H_CL_tangential} and~\eqref{eq:H_CL_normal_phase}, the relation between incident and scattered velocities components is prescribed by an exponential of a quadratic form. Because this functional form is used for all velocity components, it is possible to express the relations between all velocity components using an 8D state vector, $\vec{x} = (\vec{c},\vec{c}')^T$, where $\vec{c} = (c_{t1},c_{t2},c_{n1},c_{n2})$,  with an exponential of quadratic form as
\begin{equation}
H(\vec{x} \mid\vec{\omega} ) = H(\vec{c},\vec{c'} \mid\vec{\omega} )\propto 
\exp\left[ -\frac{1}{2} \vec{x}^T\mat{Q}(\vec{\omega})\vec{x} \right],
\end{equation} 
where $\mat{Q}(\vec{\omega})$ is the precision matrix which depends on the model parameters vector, $\vec{\omega}$. In this framework, the precision matrix for the equilibrium distribution, $f_0(\vec{c})$, is immediately identified as $2\mat{I}$.  As described in Section~\ref{sec:acc_latent}, the model parameters may be sampled from a distribution $p(\vec{\omega}\mid\boldsymbol{\lambda})$ with parameters $\vec{\lambda}$. The model parameters and their distributions define phenomenological information of the scattering process and, for the original CL kernel, include the accommodation coefficients for tangential and normal energy. The observable kernel is obtained by marginalizing over the distribution of model parameters as
\begin{equation}
\bar H(\vec c,\vec c') =
\int
H(\vec c,\vec c'\mid\vec{\omega})
p(\vec{\omega}\mid \vec{\lambda}) \, d\vec{\omega}.
\end{equation}
The case for constant accommodation coefficients is promptly recovered when the parameter distribution collapses to a Dirac delta distribution.

The scattering kernel constraints can be promptly enforced in this matrix formalism. First, non-negativity of the kernel is immediately satisfied by defining $H(\vec{c},\vec{c'} \mid\vec{\omega} )$ as an exponential function. Second, the normalization and reciprocity constraints (Eqs.~\eqref{eq:normalization}--\eqref{eq:reciprocity}) can be enforced by restricting the form of $\mat{Q}$.  To achieve this, it is useful to partition the 8D precision matrix into blocks. For a given realization of the model parameters, $\mat{{Q}}$ can be divided as
\begin{equation}
    \mat{{Q}}(\vec{\omega}) = \begin{pmatrix} \mat{{Q_{c}}} (\vec{\omega}) & \mat{Q_{cc'}}(\vec{\omega}) \\ \mat{Q_{cc'}^T}(\vec{\omega}) & \mat{{Q_{c'}}}(\vec{\omega}) \end{pmatrix},
\end{equation} 
where $\mat{{Q_{c}}}$ acts exclusively on $\vec{c}$, $\mat{{Q_{c'}}}$ affects only $\vec{c'}$ and $\mat{{Q_{cc'}}}$ represents cross terms in  $\vec{c}$ and $\vec{c'}$. Precision matrices are defined as symmetric, therefore $\mat{Q}_c = \mat{Q}^T_c$ and $\mat{Q}_{c'} = \mat{Q}^T_{c'}$. 

Reciprocity and normalization can be imposed by specifying relations between the submatrices of $\mat{Q}$. First, reciprocity requires $H(c,c')$ to be symmetric in its arguments. Because the model parameters are sampled from a distribution $p(\vec{\omega}\mid\boldsymbol{\lambda})$, the forward and the reversed scattering trajectories need to follow a reversal map $\mathcal{T}\vec{\omega}$. For example, if upon scattering from the surface $\vec{c}'$ undergoes a rotation $\phi$ about the normal direction into $\vec{c}$, during the time-reversed trajectory $\vec{c'}$ should undergo a rotation of $-\phi$. Thus, the reciprocity condition for a given realization of model parameter reads \begin{equation}\label{eq:reciprocity_params_basic}
H(\vec c,\vec c'\mid\vec{\omega}) = H(\vec c',\vec c \mid \mathcal{T} \vec{\omega}),
\end{equation} 
which imposes 
\begin{subequations}\label{eq:reciprocity_params}
    \begin{align}
    \mat{Q_c}(\vec{\omega}) 
    &= \mat{Q_{c'}}(\mathcal{T}\vec{\omega})\\
    \mat{Q_{c'}}(\vec{\omega}) 
    &= \mat{Q_c}(\mathcal{T}\vec{\omega})\\
    \mat{Q_{cc'}}(\vec{\omega}) 
    &= \mat{Q^T_{cc'}}(\mathcal{T}\vec{\omega}) \label{eq:reciprocity_params_Qcc}.
    \end{align}
\end{subequations}
Second, equilibrium preservation for a given $\vec{\omega}$, imposes an immediate constraint on $\mat{Q}$ submatrices. It requires that the marginalization of the joint equilibrium flux distribution, $P(\vec{c},\vec{c}', \vec{\omega}) = H(\vec{c},\vec{c}',\vec{\omega}) c'_n c_n f_0(\vec{c'})f_0(\vec{c})$ over either $\vec{c}$ or $\vec{c'}$ results in the same flux-weighted Maxwellian. For the marginal distributions of the incident and scattered velocities to remain identical, the diagonal blocks of the joint precision matrix must be equal. Therefore, equilibrium preservation dictates $\mat{Q_c} = \mat{Q_{c'}},$ which imposes that
\begin{equation}\label{eq:maxwell_preservation}
\mat{Q_c}(\vec{\omega})  = \mat{Q_{c}}(\mathcal{T}\vec{\omega}),
\end{equation}
i.e., that $\mat{Q_c}$ is invariant under $\mathcal{T}$. 

The only remaining constraint to impose is normalization. This condition imposes 
\begin{equation}
\int_{c_n > 0} \int \bar H(\vec c,\vec c'\mid\boldsymbol{\omega}) p(\vec{\omega}\mid \vec{\lambda})  d\boldsymbol{\lambda} d\mu =1.
\end{equation}
Because $H(\vec{c},\vec{c'} \mid\vec{\omega} )$ is strictly non-negative, it is possible to change the order of integration. As $\int p(\vec{\omega}\mid \vec{\lambda})  d\boldsymbol{\lambda} = 1$, a sufficient requirement for normalization is to require any specific parameter realization to be normalized such that $ \int_{c_n > 0} H(\vec{c},\vec{c'} \mid\vec{\omega} ) d\mu =1 $. To evaluate the normalization integral, we expand the integrand by absorbing the equilibrium measure $d\mu$ into the exponent
\begin{equation} \label{eq:expanded_integral}
    \begin{split}
        \int_{c_n > 0} H(\vec{c},\vec{c'} \mid\vec{\omega} ) d\mu \propto \int_{-\infty}^\infty \exp\left[ -\frac{1}{2} \begin{pmatrix} \vec{c} \\ \vec{c'} \end{pmatrix}^T \mathbf{M} \begin{pmatrix} \vec{c} \\ \vec{c'} \end{pmatrix}\right] d\vec{c}
    \end{split}
\end{equation}
where
\begin{equation*}
    \mathbf{M} = \begin{pmatrix} \mat{Q_c} + 2\mat{I} & \mat{Q_{cc'}} \\ \mat{Q_{cc'}^T} & \mat{Q_{c}} \end{pmatrix}.
\end{equation*}
For brevity, we omitted the explicit dependence of $\mat{M}$, $\mat{Q}$ and their submatrices on $\vec{\omega}$. Because $\mat{Q_c}$ is symmetric, the convergence of the integral depends on the positive definiteness of the top-left block
\begin{equation}\label{eq:positive_definite}
    \mat{Q_c} + 2\mat{I} \succ 0.
\end{equation}
Integration yields a residual Gaussian over $\vec{c}'$. The precision matrix of this residual Gaussian is the Schur complement, $\mat{S}$, of the block $\mat{Q_c} + 2\mat{I}$~\cite{bishop_pattern_2006}
\begin{equation}\label{eq:S}
    \mat{S} =  \mat{Q_{c}} - \mat{Q^T_{cc'}}(\mat{Q_c} + 2\mat{I})^{-1}\mat{Q_{cc'}},
\end{equation}
which must vanish for the integral to be independent of $\vec{c}'$ and satisfy normalization. Thus, setting Eq.~\eqref{eq:S} equal to zero yields
\begin{equation}\label{eq:Schur_complement}
    \mat{Q_{c}} = \mat{Q^T_{cc'}}(\mat{Q_c} + 2\mat{I})^{-1}\mat{Q_{cc'}}.
\end{equation}
Equations~\eqref{eq:reciprocity_params}, \eqref{eq:maxwell_preservation}, \eqref{eq:positive_definite}, and \eqref{eq:Schur_complement} translate  the physical constraints of reciprocity and normalization into matrix constraints.

The scattering kernel, $K(-\vec{c'} \rightarrow \vec{c}\mid\vec{\omega})$, for a given parameter realization, $\vec{\omega}$, is obtained from $\mat{Q}$ by evaluating the product $H(\vec{c},\vec{c'}) f_0(\vec{c}) = K(-\vec{c'} \rightarrow \vec{c}\mid\vec{\omega})$. The exponent of the resulting distribution  is equal to that shown in Eq.~\eqref{eq:expanded_integral}, and the mean and covariance of $K(-\vec{c'} \rightarrow \vec{c}\mid\vec{\omega})$ can be identified using standard precision matrix identities for conditional Gaussian distributions~\cite{bishop_pattern_2006}. The scattering kernel is a Gaussian distribution for $\vec{c}$ given the incident state $-\vec{c'}$, with a covariance matrix 
\begin{equation}\label{eq:covariance_from_Q}
\tilde{\mat{\Sigma}}^{-1} = \tilde{\mat{Q}}  = \mat{{Q_c} + 2\mat{I}},
\end{equation}
and mean 
\begin{equation}\label{eq:drift_matrix_from_Q}
     \tilde{\vec{\mu}}  =  \tilde{\mat{D}} (\vec{-c'})= \tilde{\mat{Q}}^{-1}\mat{{Q}_{cc'}}\, \vec{(-c')} = \tilde{\mat{\Sigma}} \mat{{Q}_{cc'}}\, \vec{(-c')},
\end{equation}
where $\tilde{\mat{D}}$ is the drift matrix. 

The matrix constraints in Eqs.~\eqref{eq:reciprocity_params}, \eqref{eq:maxwell_preservation}, \eqref{eq:positive_definite}, and \eqref{eq:Schur_complement}  and the drift and covariance matrix identities in Eqs~\eqref{eq:covariance_from_Q} and \eqref{eq:drift_matrix_from_Q} can be used to derive the CL kernel. The derivation is detailed in Appendix~A, starting from the assumption of independent velocity components and the prescription of a constant drift term for each velocity component.

So far, we have derived restrictions on the precision matrix $\mat{Q}$. However, it is more intuitive to prescribe quantities of the scattering kernel, such as the drift or the covariance matrices. For the scattering kernel to satisfy normalization and reciprocity, the constraints on matrix $\mat{Q}$ must be propagated to $\mat{D}$ and $\tilde{\mat{\Sigma}}$. First, the covariance matrix, $\tilde{\mat{\Sigma}} = (\mat{Q_c} + 2\mat{I})^{-1}$, is invariant under time reversal because $\mat{Q_c} (\vec{\omega}) = \mat{Q_c} (\mathcal{T}\vec{\omega})$, as stated in Eq.~\eqref{eq:maxwell_preservation}. Second, we can manipulate Eq.~\eqref{eq:drift_matrix_from_Q} as $\mat{Q_{cc'}}= {\mat{\Sigma}}^{-1} \mat{D}$ and substitute it into Eq.~\eqref{eq:reciprocity_params_Qcc} to obtain the reciprocity condition for $\mat{D}$
\begin{equation}\label{eq:reciprocity_latent_drift}
    \tilde{\mat{\Sigma}}^{-1}(\vec{\omega}) \mat{D}(\vec{\omega}) = \mat{D}^T(\boldsymbol{\mathcal{T}\omega}) \tilde{\mat{\Sigma}}^{-1}(\vec{\omega}).
\end{equation}
Additionally, substituting $\mat{{Q}_{cc'}} = \tilde{\mat{\Sigma}}^{-1} \mat{D}$ into the normalization condition, Eq.~\eqref{eq:Schur_complement}, yields 
\begin{equation}\label{eq:lyapunov}
\mat{\tilde{\Sigma}}^{-1}(\vec{\omega}) - \mat{D}^T(\vec{\omega})\mat{\tilde{\Sigma}}^{-1}(\vec{\omega})\mat{D}(\vec{\omega}) = 2\mat{I}.
\end{equation}
Substituting Eq.~\eqref{eq:reciprocity_latent_drift} into Eq.~\eqref{eq:lyapunov} and multiplying by $\mat{\tilde{\Sigma}}$ on the right yields
\begin{equation}\label{eq:rec_plus_norm}
    \mat{\tilde{\Sigma}} =  \frac{1}{2}(\mat{I} - \mat{D}^T(\vec{\omega})\mat{D}^T(\mathcal{T}\vec{\omega})) = \frac{1}{2}(\mat{I} - \mat{S}).
\end{equation}
Thus, defining $\mat{D}$ such that the solution of equation~\eqref{eq:rec_plus_norm} yields a symmetric and positive-definite $\mat{\tilde{\Sigma}}$, results in a scattering kernel which satisfies the normalization and reciprocity constraints. Requiring $\mat{\tilde{\Sigma}}. = \mat{\tilde{\Sigma}}^T$ and $\mat{\tilde{\Sigma}} \succ 0$ imposes the following conditions on $\mat{D}$ 
\begin{subequations}
    \begin{align}
        &\mat{S} = \mat{D}^T(\vec{\omega})\mat{D}^T(\mathcal{T}\vec{\omega}) = \mat{S}^T \\
        &\mat{I} - \mat{S} \succ 0.
    \end{align}
\end{subequations}

\begin{figure}[tb] 
    \centering
    \includegraphics[width=\linewidth]{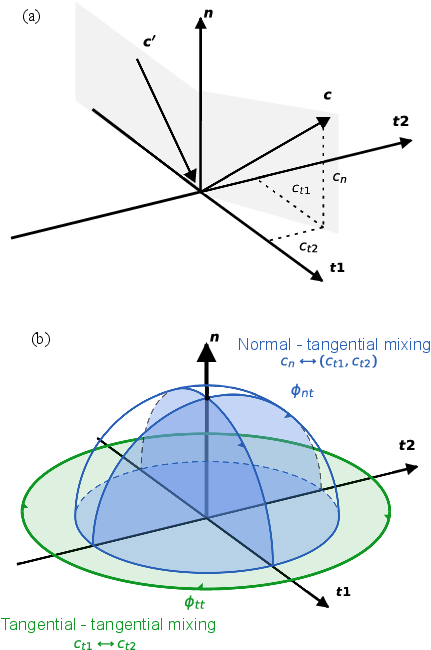}
    \caption{Schematic illustration of the velocity frame of reference (a) and of the coefficients governing the mixing of the scattered velocity components.}
    \label{fig:schematic_velocities} 
\end{figure} 

We have constructed $\mat{D}$ so that it satisfies these conditions by separating the scattering process into three distinct physical effects: mixing between the two different tangential velocity components, mixing between tangential and normal velocity components, and energy/momentum accommodation. We introduce a stochastic drift matrix $\mat{D}(\phi_{tt},\phi_{nt},\alpha_n,\alpha_t )$ dependent on two stochastic rotation angles $\phi_{tt}$ and $\phi_{nt}$ (see Fig.~\ref{fig:schematic_velocities}), and on the stochastic accommodation coefficients $\alpha_n$ and $\alpha_t$, as detailed in Section~\ref{sec:acc_latent}.  For simplicity, we will omit the dependence of the drift matrix on the accommodation coefficients until the end of this section. The drift matrix is  decomposed as the product of two matrices as 
\begin{equation}\label{eq:drift_matrix_decomp}
\mat{D}(\phi_{tt},\phi_{nt}) = \mat{R}_{4D}(\phi_{tt})  \mat{M}_{4D}(\phi_{nt}).
\end{equation}
The first term, $\mat{R}_{4D}(\phi_{tt})$, is a block-rotation matrix that mixes the tangential velocity components $(c_{t1} \leftrightarrow c_{t2})$ 
\begin{equation}\label{eq:Matrix_R}
\mat{R}_{4D}(\phi_{tt}) = \begin{pmatrix} \mat{R}_{2D}(\phi_{tt}) & \mat{0} \\ \mat{0} & \mat{R}_{2D}(\phi_{tt}) \end{pmatrix}
\end{equation}
where $\mat{R}_{2D}(\phi_{tt}) = \begin{pmatrix} \cos{\phi_{tt}} & \sin{\phi_{tt}} \\ -\sin{\phi_{tt}} & \cos{\phi_{tt}}\end{pmatrix}$ is a standard 2D rotation matrix. The normal velocity components are rotated by the same angle, the reason for which will become obvious in the next paragraph. As stated previously, under time-reversal, $\mathcal{T}\phi_{tt} = -\phi_{tt}$, i.e., tangential-tangential rotation is time-odd. Thus, under time reversal, $\mat{R}_{4D}$ maps to its transpose
\begin{equation}
    \mat{R}_{4D}(\mathcal{T} \phi_{tt}) = \mat{R}_{4D}(-\phi_{tt}) = \mat{R}_{4D}^T( \phi_{tt}),
\end{equation}
which allows us to write $$\mat{S} = \mat{M}_{4D}^T (\phi_{nt}) \mat{R}_{4D}^T(\phi_{tt}) \mat{M}_{4D}^T (\mathcal{T}\phi_{nt}) \mat{R}_{4D}(\phi_{tt}).$$  If we build $\mat{M}_{4D}$ such that $\mat{M}_{4D}^T (\mathcal{T}\phi_{nt})$ commutes with $\mat{R}_{4D}(\phi_{tt})$, then $\mat{S}$ will depend solely on $\mat{M}_{4D}$ because $\mat{R}_{4D}^T(\phi_{tt}) \mat{R}_{4D}(\phi_{tt}) = \mat{I}$.

Matrix $\mat{M}_{4D}(\phi_{nt})$ was constructed to be symmetric and commute with $\mat{R}_{4D}$ by making each matrix block proportional to a scaled identity matrix. The matrix is used to mix the tangential and normal velocity components $(c_{ti} \leftrightarrow c_{ni})$  through a mixing angle $\phi_{nt}$ and scale them according to the accommodation coefficients $\alpha_n$ and $\alpha_t$ as 
\begin{equation}\label{eq:scaling_matrix}
    \mat{M}_{4D}(\phi_{nt}) = \begin{pmatrix} \mu_t \cos(\phi_{nt}) \mat{I}_2& \beta \sin(\phi_{nt})\mat{I}_2 \\ \beta \sin(\phi_{nt}) \mat{I}_2 &  -\mu_n \cos(\phi_{nt}) \mat{I}_2\end{pmatrix},
\end{equation}
where $\mu_i = \sqrt{1-\alpha_i}$, and $\beta$ is a mixing parameter of the normal and tangential velocity components. The mixing between normal and tangential components of velocity couples the normal component equally into both tangential axes, as shown by the symmetric off-diagonal blocks $\beta \sin(\phi_{nt})\mat{I}_2$. Thus, $\phi_{nt}$ mixes tangential energy to normal energy, is non-directional, and remains identical whether energy flows from normal to tangential velocity components or in the reverse direction. Thus, $\phi_{nt}$ is time-even ($\mathcal{T}\phi_{nt} = \phi_{nt}$). Because, $\mat{M}_{4D}$ is symmetric, $\mat{M}_{4D}(\mathcal{T}\phi_{nt}) = \mat{M}_{4D}(\phi_{nt}) = \mat{M}_{4D}^T(\phi_{nt})$. Consequently, the time-reversed drift matrix reads $\mat{D}(\mathcal{T}\phi_{nt}, \mathcal{T}\phi_{tt}) = \mat{R}_{4D}^T(\phi_{tt}) \mat{M}_{4D}(\phi_{nt}) $ and, because $\mat{M}_{4D}$ and $\mat{R}_{4D}$ commute, $\mat{S} = \mat{M}_{4D}\mat{M}_{4D} =\mat{M}_{4D}^2$. Moreover, because $\mat{M}_{4D}$ is symmetric, its square is symmetric, and so is $\mat{\tilde{\Sigma}} = \mat{I} - \mat{S} = \mat{\tilde{\Sigma}^T}$. Thus, it remains to chose $\beta$ such that
\begin{equation}\label{eq:sigma_m4d}
\mat{\tilde{\Sigma}} =  \frac{1}{2}(\mat{I} -\mat{M^2_{4D}}) \succ 0
\end{equation}
which is equivalent to imposing that the eigenvalues $\lambda_i$ of $\mat{M}_{4D}$ satisfy $|\lambda_i| < 1$. The eigenvalues of $\mat{M}_{4D}$ are\begin{equation}\label{eq:eigenvalues}
    \begin{split}
        \lambda_\pm ={} & \frac{\cos(\phi_{nt})(\mu_t-\mu_n)}{2} \\
        & \pm \frac{\sqrt{\cos^2(\phi_{nt})(\mu_t+\mu_n)^2
        + 4\beta^2\sin^2(\phi_{nt})}}{2}.
    \end{split}
\end{equation}
The eigenvalues depend on $\phi_{nt}$ and $\beta$ and can be larger than one for arbitrary  $\beta$. Thus, we set $\beta = \sqrt{\mu_t \mu_n}$ as it ensures that the magnitudes of the eigenvalues are bounded between 0 and 1, for all values of $\phi_{nt}$ (See Appendix~C), thus guaranteeing that the covariance matrix $\mat{\tilde{\Sigma}}$ is positive definite. Additionally, choosing $\beta = \sqrt{\mu_t \mu_n}$ is the only way for the scattered energy not to depend on $\phi_{nt}$, when $\alpha_t = \alpha_n$. If $\alpha_t \neq \alpha_n$, then scattered energy depends on $\phi_{nt}$ as   
\begin{equation}
    \lVert \vec{c} \rVert^2 = c'^2_{t1}\mu_t^2 + c'^2_{n}\mu_n^2  +   \sin^2(\phi_{nt}) (\mu_n - \mu_t) (\mu_t c'^2_{t1} - \mu_n c'^2_{n}),
\end{equation}
and can increase or decrease with $\phi_{nt}$ (compared to the case $\phi_{nt} = 0$) depending on the relative magnitude of each velocity component as well as the relative magnitude of $\mu_t$ and $\mu_n$. (See Appendix~C). 

So far, we have shown that the normalization condition, Eq.~\eqref{eq:rec_plus_norm},  and the reciprocity condition, Eq.~\eqref{eq:reciprocity_latent_drift}, are satisfied for the present kernel, defined by our choice of $\mat{D}$. However, the reciprocity condition in Eq.~\eqref{eq:reciprocity_latent_drift} refers to a specific realization of model parameters, i.e., 
\begin{equation}\label{eq:reciprocity_parameters}
    H(\vec{c}, \vec{c}' \mid \phi_{nt}, \phi_{tt}) = H(\vec{c}', \vec{c} \mid \phi_{nt}, -\phi_{tt}).
\end{equation} 
Reciprocity for the kernel marginalized over all parameter realizations, $\bar{H}(\vec{c}, \vec{c'}) = \bar{H}(\vec{c'}, \vec{c})$, still remains to be proven.  To evaluate reciprocity of $\bar{H}(\vec{c}, \vec{c}')$, we integrate $H(\vec{c}, \vec{c}' \mid \phi_{nt}, \phi_{tt})$ over the prescribed probability distribution of model parameters, $p(\phi_{nt}, \phi_{tt})$, yielding 
\begin{equation}\label{eq:reciprocity_forward}
    \bar{H}(\vec{c}, \vec{c'}) = \iint H(\vec{c}, \vec{c'} \mid \phi_{nt}, \phi_{tt}) p(\phi_{nt}, \phi_{tt}) \, d\phi_{nt} \, d\phi_{tt}.
\end{equation}
The same procedure can be applied to the kernel with reversed arguments 
\begin{equation}\label{eq:reciprocity_reverse}
    \bar{H}(\vec{c}', \vec{c}) = \iint H(\vec{c}', \vec{c} \mid \phi_{nt}, \phi_{tt}) p(\phi_{nt}, \phi_{tt}) \, d\phi_{nt} \, d\phi_{tt}.
\end{equation}
Substituting the reciprocity identity, Eq.~\eqref{eq:reciprocity_params_basic}, into Eq.~\eqref{eq:reciprocity_forward} yields
\begin{equation}
    \bar{H}(\vec{c}, \vec{c}') = \iint H(\vec{c}', \vec{c} \mid \phi_{nt}, -\phi_{tt}) p(\phi_{nt}, \phi_{tt}) \, d\phi_{nt} \, d\phi_{tt}.
\end{equation}
We can apply a change of variables by mapping $\phi_{tt} \rightarrow -\phi_{tt}$. The differential transforms as $d\phi_{tt} \rightarrow -d\phi_{tt}$ and the minus signed is absorbed in the integration limits resulting in
\begin{equation}
    \bar{H}(\vec{c}, \vec{c}') = \iint H(\vec{c}', \vec{c} \mid \phi_{nt}, \phi_{tt}) p(\phi_{nt}, -\phi_{tt}) \, d\phi_{nt} \, d\phi_{tt}.
\end{equation}
For this expression to equal Eq.~\eqref{eq:reciprocity_reverse}, the integrands must match, which is the case only if the probability distribution of model parameters is even in $\phi_{tt}$
\begin{equation}\label{eq:prior_reciprocity}
    p(\phi_{nt}, \phi_{tt}) = p(\phi_{nt}, -\phi_{tt}).
\end{equation}
Thus, the reciprocity condition imposes a symmetry constraint on the distribution of model parameters. 

In the derivations shown in this section, we have omitted accommodation coefficients from the arguments of the drift and covariance matrices. When the accommodation coefficients are randomly distributed, they still act as scalar multipliers for energy transfer in $\mat{M}_{4D}$ (Eq.~\ref{eq:scaling_matrix}). Therefore, like $\phi_{nt}$, they are time-even ($\mathcal{T}\alpha_i = \alpha_i$). Thus, prescribing a probability density of model parameters as 
\begin{equation}\label{eq:prior_reciprocity_2}
    p(\phi_{nt}, \phi_{tt}, \alpha_t, \alpha_n) = p(\phi_{nt}, -\phi_{tt}, \alpha_t, \alpha_n)
\end{equation}
results in a kernel which satisfies both the reciprocity and the normalization conditions provided their distributions are valid probability density functions.

Note that the original CL kernel is easily retrieved based on Eq.~\eqref{eq:drift_matrix_decomp} and Eq.~\eqref{eq:sigma_m4d}.  Setting  $\phi_{nt} = \phi_{tt} = 0$ in $\mat{D}$ ensures independence of velocity component and yields 
\begin{equation}\label{eq:CCL_conv_CL_D}
    \mat{D} = \operatorname{diag} \left( \sqrt{1-\alpha_i} \right).
\end{equation}
Substituting this into Eq.~\eqref{eq:sigma_m4d} yields
\begin{equation}\label{eq:CCL_conv_CL_Sigma}
\mat{\tilde{\Sigma}} = \frac{1}{2} \left( \mat{I} - \mat{D}^2 \right) = \operatorname{diag} \left( \frac{1}{2} \left[ 1 - (1-\alpha_i) \right] \right) = \operatorname{diag} \left( \frac{\alpha_i}{2} \right),    
\end{equation}
which is the CL kernel formulation provided $\alpha_i$ are constants.

\subsection{Definition of Parameter Distributions}\label{subsec:model_def}

Here, we detail our choices for the distributions of the accommodation coefficients $(\alpha_n, \alpha_t)$ and velocity mixing angles $(\phi_{nt},\phi_{tt})$.  The scattering model derived in Section~\ref{sec:matrix_formalism} is compatible with any distribution of model parameters, $p(\vec{\omega})$, that is a valid probability density function, and that respects the time-reversal symmetries imposed by the reciprocity condition, Eq.~\eqref{eq:prior_reciprocity_2}. To limit the number of distribution parameters, $\vec{\lambda}$, we chose not to prescribe correlations between model parameters, $\vec{\omega}$, and assumed the distributions of each model parameter to be independent such that 
\begin{equation}
    p(\vec{\omega}) = p(\alpha_t)p(\alpha_n)p(\phi_{nt})p(\phi_{tt}).
\end{equation}
While this particular choice of $p(\vec{\omega})$ holds the least amount of distribution parameters, prescribing correlations between model parameters would not compromise any of the basic scattering kernel properties of positivity, normalization, or reciprocity, and would result in a more flexible model.

The accommodation coefficients $\alpha_t$ and $\alpha_n$ must lie within the interval $[0,1]$. Thus, the beta distribution is a natural choice for the distribution of these accommodation coefficients. For a given accommodation coefficient $\alpha_i \sim \mathrm{Beta}(a_i,b_i)$, the distribution is parameterized by shape parameters $a_i > 0$ and $b_i > 0$  with probability density function
\begin{equation}
    p(\alpha_i \mid a_i, b_i) = \frac{1}{\mathrm{B}(a_i,b_i)} \alpha_i^{a_i-1} (1-\alpha_i)^{b_i-1}    
\end{equation}
where $\mathrm{B}(a,b)$ is the Beta function acting as a normalization constant. For a gas-surface scattering kernel, it is more intuitive to parameterize the distribution in terms of its mean ($\langle \alpha_i \rangle$) and standard deviation ($\sigma_{\alpha_i}$), which are related to the shape parameters by
\begin{subequations}
    \begin{align}
        &\mu_{\alpha_i} = \frac{a_i}{a_i + b_i}, \\
        &\sigma_{\alpha_i}^2 = \frac{a_i b_i}{(a_i + b_i)^2(a_i + b_i + 1)}.
    \end{align}
\end{subequations}
Because the Beta distribution is  restricted to $[0,1]$, the maximum standard deviation for a given mean is bounded by $\sigma_{\alpha_i}^2 < \mu_{\alpha_i}(1 - \mu_{\alpha_i})$. This parametrization exhibits a desirable limiting behavior: as $\sigma_{\alpha_i} \to 0$,  the Beta distribution converges to a Dirac delta function, $\delta(\alpha_i - \mu_{\alpha_i})$, which allows  recovery of the case of deterministic accommodation coefficients. 

The mixing angles $(\phi_{tt}$ and $\phi_{nt})$ are restricted to the interval $[-\pi, \pi]$. The distribution of $\phi_{tt}$ was set as a wrapped Cauchy distribution centered at $\phi_{tt} = 0$
\begin{equation}
    f(\phi_{tt} \mid \kappa_{tt})
= \frac{1-\kappa_{tt}^2} {2\pi\left(1+\kappa_{tt}^2-2\kappa_{tt}\cos(\phi_{tt} )\right)},
\end{equation}
where $\kappa_{tt} \geq 0$ controls the width of the distribution, and thus, the degree of tangential-tangential mixing. While alternative distribution such as von Mises or wrapped normal distributions were considered, we used a wrapped Cauchy distribution due to its heavier tails. For $\kappa_{tt} = 0$, the wrapped Cauchy distribution reduces to the uniform distribution $u \sim \mathcal{U}(-\pi,\pi)$, and complete tangential-tangential mixing is imposed. As $\kappa_{tt} \rightarrow 1$, the distribution becomes increasingly concentrated around 0 and converges to a Dirac delta function recovering a CL kernel uncoupled in the tangential directions. 

The distribution of  $\phi_{nt}$ has support on $[0, \pi/2]$, and was defined such that it reduces to the probability distribution of polar angles for a cosine distribution $p(\phi_{nt}) = \sin(2\phi_{nt})$ as one of its limiting cases~\cite{greenwood_correct_2002}. The mixing angle $\phi_{nt}$ is sampled through the transformation 
\begin{equation}
    \phi_{nt}=\arcsin(\sqrt{u}),
\end{equation}
where $u \sim \mathrm{Beta}(1,1+ \frac{\kappa_{nt}}{1-\kappa_{nt}})$ and $\kappa_{nt} \geq 0$ controls the width of the distribution. When $\kappa_{nt} = 0$, the beta distribution becomes uniform on $[0,1]$ and $p(\phi_{nt}| \kappa_nt) = \sin(2\phi_{nt})$, while as $\kappa_{nt} \rightarrow 1$ the distribution increasingly concentrates near $\phi_{nt} = 0$, degenerating into the uncoupled CL kernel in tangential and normal directions.  Prescribing $p(\phi_{nt}) = \sin(2\phi_{nt})$ allows representing cosine scattering with incomplete accommodation in the joint limit case of $\kappa_{nt} = \kappa_{tt} =  0$ and $\mu_t = \mu_n$, as shown in Appendix~D.

\section{Numerical Implementation and Verification}\label{sec:implem_verif}
Similar to the CL kernel~\cite{lord_extensions_1991}, the CCL kernel is particularly suitable for implementation into Monte Carlo calculations. In Section~\ref{sec:sampling_algorithm}, we detail a straightforward numerical implementation of the CCL model into Monte Carlo calculations such as the Direct Simulation Monte Carlo (DSMC) method. Section~\ref{sec:computational_cost} evaluates the computational cost of the CCL kernel and compares it to the cost of the original CL kernel and of a hybrid physical-CL scattering model used previously in the modeling of high-velocity gas-surface scattering dynamics. Finally, Section~\ref{sec:CCL_behavior} details the parametric behavior of the CCL model parameters by evaluating the effects of each model parameter on the distribution of each scattered velocity component as well as the distribution of the scattered velocity magnitude.

\subsection{Sampling Algorithm}\label{sec:sampling_algorithm}

In a Monte Carlo calculation,  the kernel $\bar{H}(\vec{c}, \vec{c}')$ is used to sample the scattered velocity in individual collision events. Because, for a given model parameter realization, the kernel $K(\vec{c}, \vec{c}' \mid \vec{\omega})$ is a multivariate Gaussian, the scattered velocity vector $\vec{c}$ can be efficiently generated using standard sampling techniques. For a given incident velocity vector $\vec{c}'$, the sampling procedure is executed as follows:
\begin{enumerate}
    \item Model parameter sampling: A specific realization of model parameters $\vec{\omega} = (\phi_{nt}, \phi_{tt}, \alpha_n, \alpha_t)$ is drawn from the prescribed joint probability density $p(\vec{\omega})$ based on the distribution parameters $\boldsymbol{\lambda} = (\langle \alpha_n \rangle ,\langle \alpha_t \rangle, \sigma_{\alpha_n} , \sigma_{\alpha_t}, \kappa_{tt}, \kappa_{nt} )$. 
    \item Matrix Assembly: The model parameters are used to calculate the drift matrix  $\mat{D}(\vec{\omega}) = \mat{M}_{4D}\mat{R}_{4D}$ with Eq.~\eqref{eq:Matrix_R} and Eq.~\eqref{eq:scaling_matrix}.
    \item Drift Calculation: The mean of the scattered velocity is calculated based on the incident velocity and drift matrix as $$\vec{\mu}_c = \mat{D}(\vec{\omega}) \vec{c}'.$$
    \item Covariance Calculation: The conditional covariance matrix is evaluated as $\mat{\tilde{\Sigma}}(\vec{\omega}) = \frac{1}{2}(\mat{I} - \mat{M}_{4D}^2)$. Because we proved that $\mat{\tilde{\Sigma}}$ is symmetric and positive  definite, we can compute its lower-triangular Cholesky decomposition factor, $\mat{L}$, such that $\mat{L}\mat{L}^T = \mat{\tilde{\Sigma}}$.
    \item Velocity Generation: A 4D vector of independent, standard normal random variables is drawn, $\vec{z} \sim \mathcal{N}(\vec{0}, \mat{I})$. The scattered velocity vector is generated by scaling these standard variables by the Cholesky factor and shifting them by the mean scattered velocity as $$\vec{c} = \vec{\mu}_c + \mat{L}\vec{z}.$$
\end{enumerate} 
The scattered velocity is then obtained by  extracting the tangential components $(c_{t1}, c_{t2})$ and calculating the normal velocity $c_n = \sqrt{c_{n1}^2 + c_{n2}^2}$. By simulating millions of discrete collisions, the ensemble  converges to the macroscopic kernel $\bar{H}(\vec{c}, \vec{c}')$.

This CCL model algorithm was implemented in Fortran and linked to Python for post-processing purposes using ``f2py''. Beta and Cauchy random variables were generated using the Fortran interface to the GNU scientific library (GSL). The code is available in Supplementary Material. 

\subsection{Computational Cost}\label{sec:computational_cost}

To evaluate the computational cost of the CCL kernel, we timed its runtime for different numbers of scattered particles and compared it to the runtime of the CL kernel and of the washboard-CL hybrid approach. As initial conditions, we set an incident velocity magnitude of $\lVert \vec{c'} \rVert = 10$ and an incidence angle of $\theta_i = \ang{45}$ such that $\vec{c'} = 10 (\sqrt{2}/2,0,-\sqrt{2}/2)$, and used the following distribution parameters $\boldsymbol{\lambda} = (\langle \alpha_n \rangle ,\langle \alpha_t \rangle , \sigma_{\alpha_n}, \sigma_{\alpha_t}, \kappa_{tt}, \kappa_{nt} ) = (0.5,0.2,0.5,0.2,0.7,0.5)$. For the CL kernel, we set $\alpha_n = \alpha_t = 0.5$, while for the washboard-CL model we used $A = 0.6$, $\alpha_n = 0.8$, $W = \qty{0}{\kilo\joule\per\mole}$.  The calculations were performed  sequentially on a single CPU core of a 3.2 GHz M1 MacBook processor. Ten numerical trials were performed for each number of sampled particles and the execution time was taken as the minimum execution time of the 10 trials.

\begin{figure}[tb] 
    \centering
    \includegraphics[width=\linewidth]{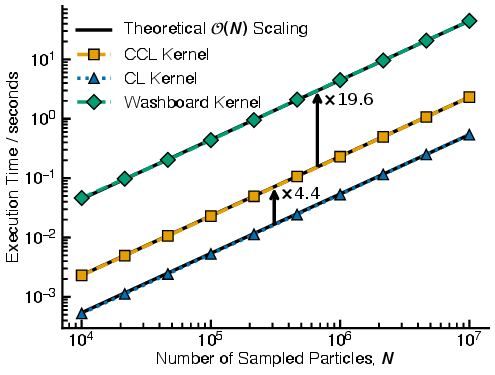}
    \caption{Execution time versus the number of sampled particles for the CCL, CL, and hybrid washboard-CL kernels. }
    \label{fig:execution_time}
\end{figure}

Figure~\ref{fig:execution_time} shows the minimum execution time over ten trials for all models and for different number of scattered particles. The implementations of all models exhibit linear time complexity, as expected given that each scattering event is evaluated independently.  We calculated the ratio of execution times between CCL and CL kernels and found it to be an approximately constant factor of approximately 4.4, independent of the number of sampled particles. The increase in computational cost for the CCL model stems from two main factors. First, operations such as the matrix product and covariance matrix calculations are more complex than the CL kernel algorithm and represent approximately $ 60\%$ of the CCL kernel runtime. Second, contrary to the CL kernel, the CCL kernel requires sampling accommodation coefficients and mixing angles. These quantities are sampled from beta and wrapped Cauchy distributions which are more computationally demanding than the sampling of uniformly distributed numbers. Parameter sampling accounts for approximately $ 40\%$ of the model's runtime.  

For the hybrid washboard-CL model, its computational cost was about 19.6 times higher than that of the CCL model.  The computational cost of the hybrid washboard-CL model stems primarily from the simulation of multiple collisions with the surface, and the sampling of the orientation of the local surface normal for each of these collisions. Importantly, while the CL and CCL model have computational costs of the same order of magnitude, the hybrid washboard-CL kernel is more than one order of magnitude more expensive than either the CL or CCL models. These results demonstrate the computational efficiency of the CCL kernel relative to existing models for rarefied high-velocity flows.

\subsection{Reduction to the  CL Model and Parametric Behavior}\label{sec:CCL_behavior}

\begin{table}[tb]
\caption{\label{tab:test_cases} Parameter sets used for the numerical test case. The columns list the means and standard deviations of the tangential and normal energy accommodation coefficients ($\alpha_n$ and $\alpha_t$), as well as the concentration parameters ($\kappa_{tt}$ and $\kappa_{nt}$). A small perturbation, $\epsilon = 1\times 10^{-4}$, is used to sample approximations of a Dirac delta function from the model parameter distributions $p(\alpha_t)$, $p(\alpha_n)$, $p(\phi_{tt})$ and $p(\phi_{nt})$.}
\begin{ruledtabular}
\begin{tabular}{lcccccc} 
\textrm{Parameter Set}&
\textrm{$\langle \alpha_n \rangle $}&
\textrm{$\langle \alpha_t \rangle $}&
\textrm{$\sigma_{\alpha_n}$}&
\textrm{$\sigma_{\alpha_t}$}&
\textrm{$\kappa_{tt}$}&
\textrm{$\kappa_{nt}$}\\
\colrule
Set 1 & 0.5 & 0.5 & 0.0+$\epsilon$ & 0.0+$\epsilon$ & 1-$\epsilon$ & 1-$\epsilon$ \\
Set 2  & 0.5 & 0.5 & 0.2 & 0.2 & 1-$\epsilon$ & 1-$\epsilon$ \\
Set 3  & 0.5 & 0.5 & 0.0+$\epsilon$ & 0.0+$\epsilon$ & 0.7     & 0.5      \\
Set 4  & 0.5 & 0.5 & 0.2 & 0.2 & 0.7     & 0.5      \\
\end{tabular}
\end{ruledtabular}
\end{table}

We illustrated the effect of each parameter of the CCL model by calculating the scattered velocity distributions for $\lVert \vec{c'}\rVert = 10$, and $\theta_i = \ang{45}$ across four distinct parameters sets. These parameter sets are summarized in Table~\ref{tab:test_cases} and were selected to isolate two effects: the treatment of accommodation coefficients $\alpha_t$ and $\alpha_n$ as random variables with non-zero variance, and the introduction of mixing angles $\phi_{nt}$ and $\phi_{tt}$, which are governed by their respective concentration parameters $\kappa_{nt}$ and $\kappa_{tt}$. Parameter set 1 sets an approximately zero variance ($\sigma_i = \epsilon = 1\times 10^{-4}$) for all model parameters and, thus, approximates the deterministic limit of the CCL model. Parameter set 2 introduces finite variance into the distributions of $\alpha_t$ and $\alpha_n$ but assumes no mixing of velocity components  ($\phi_{nt} = \phi_{tt} \approx 0$). Alternatively, parameter set 3 includes mixing of velocity components by setting $\kappa_{tt}$ and $\kappa_{nt}$ lower than 1, while prescribing deterministic accommodation coefficients. Finally,  parameter set 4 treats both the accommodation coefficients and mixing angles as random variables with non-zero variance, and represents a typical parameter configuration for the CCL model.

\begin{figure}[tb] 
    \centering
    \includegraphics[width=\linewidth]{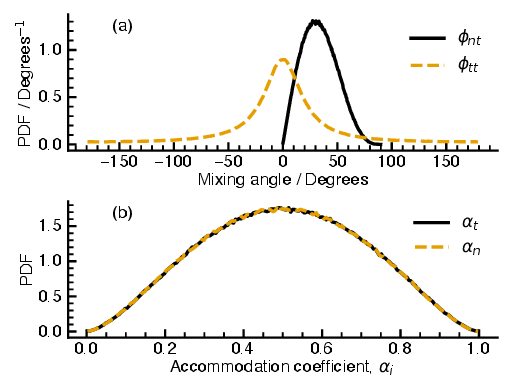}
    \caption{Distribution of the CCL model parameters in set 4. Panel (a) shows the distributions of the mixing angles $\phi_{nt}$ and $\phi_{tt}$, while panel (b) shows the distributions of the tangential and normal energy accommodation coefficients, $\alpha_t$ and $\alpha_n$.}
    \label{fig:priors}
\end{figure}

Figure~\ref{fig:priors} shows the distributions of the mixing angles and accommodation coefficients obtained with parameter set 4. The tangential-tangential mixing angle  $\phi_{tt}$ is distributed symmetrically around $\phi_{tt} = \ang{0}$ and exhibits heavy tails characteristic of a wrapped-Cauchy distribution. The normal-tangential mixing angle, $\phi_{nt}$, features a broad distribution strictly bounded between $\ang{0}$ and $\ang{90}$. The distribution is slightly skewed to the left, when compared with the limiting case $p(\phi_{nt}) = \sin(2\phi_{nt})$. The accommodation coefficients, $\alpha_t$ and $\alpha_n$, are distributed according to identical symmetric beta distributions centered at $\alpha_t = \alpha_n = 0.5$.

\begin{figure}[!htbp] 
    \centering
    \includegraphics[width=\linewidth]{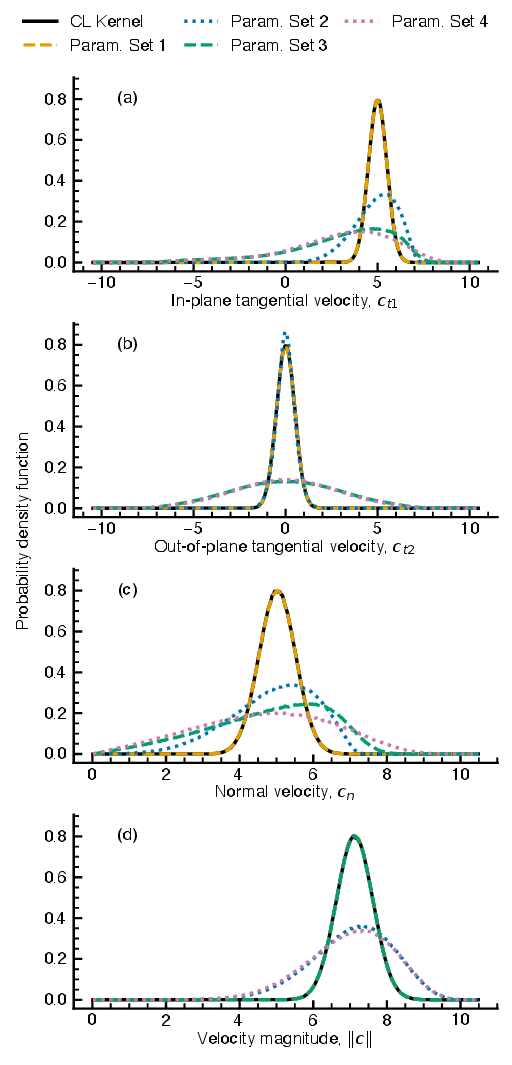}
    \caption{Probability density functions (PDF) for the tangential and normal velocity components, as well as for the velocity magnitude. The output of the CL kernel with $\alpha_t = \alpha_n = 0.5$ is compared with the output of the CCL kernel for the 4 parameter sets denoted in Table~\ref{tab:test_cases}. Panel (a) shows $c_{t1}$, (b) $c_{t2}$, (c) $c_{n}$, and (d) $\lVert \vec{c} \rVert$.}
    \label{fig:pdf_plots}
\end{figure}

Figure~\ref{fig:pdf_plots} shows the probability density functions for the  components of scattered velocity  obtained for CCL kernel with the different parameter sets and for the CL kernel. The scattered velocity distributions for the CL kernel and for the CCL kernel with parameter set 1 overlap perfectly, as expected based on Eqs.~\eqref{eq:CCL_conv_CL_D}, and~\eqref{eq:CCL_conv_CL_Sigma} in Section~\ref{sec:matrix_formalism}. Figures~\ref{fig:pdf_plots} (a) and (c) show that the velocity distributions for $c_{t1}$ and $c_{n}$ corresponding to parameter set 2 are broader than those of the CL kernel. As discussed in Section~\ref{sec:acc_latent}, the variance of the distributions for each component is proportional to the square of the incident velocity component ${c'^{2}_i}$ and the variance in the accommodation coefficient. This dependence on the incident velocity component explains why the distribution for $c_{t2}$, shown in Figure~\ref{fig:pdf_plots} (b), remains nearly identical to that of the CL kernel even when $\operatorname{Var}[\alpha_t] \neq 0$; because $c'_{t2} = 0$, the additional variance term is absent. However, even with equal variances, the distribution of $c_{t2}$ changes from a pure Gaussian (parameter set 1) to a Gaussian scale mixture with slightly higher peak and heavier tails (parameter set 2).  Additionally, the distribution of the velocity magnitude obtained with parameter set 2 (Figure~\ref{fig:pdf_plots} (d)) is significantly broader than that of the CL kernel. Because the increase in broadness in distributions of each velocity component is uncorrelated, the distribution of $\lVert \vec{c} \rVert$ is broader.

For parameter set 3,  the chosen concentration parameters $\kappa_{tt}$ and $\kappa_{nt}$, cause each individual velocity component to exhibit higher variance than that observed for parameter set 2 or for the CL kernel (Figures~\ref{fig:pdf_plots} (a)-(c)). Nonetheless, the velocity magnitude (Figure~\ref{fig:pdf_plots} (d)) remains similar to that of the CL kernel. This is a consequence of the form of matrix $\mat{D}$ in Eq.~\eqref{eq:scaling_matrix}. While the individual velocity components are mixed, when $\alpha_t = \alpha_n$, energy accommodation is governed solely by the deterministic accommodation coefficients.  Finally, parameter set 4 exhibits broadened velocity distributions for all components of scattered velocity and for the velocity magnitude. This demonstrates that while  treating either the accommodation coefficients or  the mixing angles as stochastic quantities can increase variance in specific velocity components, achieving increased variance across $c_{t1}$, $c_{t2}$, $c_{n}$ and $\lVert \vec{c} \rVert$ requires all model parameters, $\alpha_n$, $\alpha_t$, $\phi_{tt}$, and $\phi_{nt}$, to be non-deterministic.

\section{Comparison with Molecular Beam Experiments}\label{sec:comparison_MBEAM}
In this section, we evaluate the capability of the CCL model proposed in Section~\ref{sec:CCL_model} to fit molecular beam-surface scattering data in two different scattering regimes. First, Section~\ref{sec:BSF-30} uses data collected for a 5 eV \ce{O}-atom beam scattering from a smooth \ce{SiO2} surface at four incident angles. The scattering is in the structure regime and the data provide a stringent test to evaluate the kernel performance in  high-velocity non-equilibrium conditions consistent with external flow over a satellite. Second, Section~\ref{sec:Rettner}  uses data collected for Xe-atom beams with six different translational energies scattering from a \ce{Pt(111)} surface. The data were collected for incident beams at thermal and hyperthermal energies and the transition between the two, and is used as a test of the model capability to fit data in different scattering regimes.

The data from the molecular beam-surface scattering experiments used in Section~\ref{sec:BSF-30} and \ref{sec:Rettner} include two quantities: the relative flux of particles per unit solid angle at different polar and azimuthal angles, and the average final energy of atoms scattered at different polar and azimuthal angles. These quantities can be retrieved from the output of the CCL kernel: we simulated one million particles and computed the corresponding angular flux distribution per unit solid angle by converting scattered velocities into a two-dimensional probability density of polar and azimuthal angles. This density is then normalized by the sine of the polar angle. A similar procedure relates average final energy to the deflection angle.  To compare experimental and numerical angular distributions the normalized probability densities were scaled by the same constant for all incident angles. The scaling constant was fitted together with the model parameters.

Best-fit model parameters were determined by minimizing an objective function, $S$, which includes information on the angular flux and the final-to-incident energy ratio. $S$ is defined as 
\begin{equation}
S = \sum_{i} \left[ R_{\text{flux}}(\theta_i) + R_{\text{energy}}(\theta_i) \right],
\end{equation}
where $R_{\text{flux}}$ denotes normalized residuals for the angular flux and $R_{\text{energy}}$ denotes residuals for the ratio of  final to incident average energies weighted by the flux at $\theta_f$ across all available incident angles, $\theta_i$. For a given observable $j$ (representing either the flux or the energy ratio), the residual term $R_{j}(\theta_i)$ was computed as the mean squared error between the experimental data, $\Phi_{\text{exp}}$, and the simulated data, $\Phi_{\text{sim}}$, and  normalized by the squared maximum dynamic range of the experimental dataset $\Delta_j$ as
\begin{equation}
R_{j}(\theta_i) = \frac{1}{\Delta_j^2} \left[ \frac{1}{N} \sum_{k=1}^{N} \left( \Phi_{\text{exp}}^{(k)} - \Phi_{\text{sim}}^{(k)} \right)^2 \right],
\end{equation}
where $N$ denotes the number of final angles measured for a given incident angle $\theta_i$, and $k$ indexes each final angle in the dataset. 

The minimization of $S$ was performed using the Optuna Python library~\cite{akiba_optuna_2019}, with a tree-structured Parzen estimator algorithm. The optimization searched for a single parameter set that fit all incident angles $\theta_i$. Multivariate sampling was enabled to account for dependencies between the parameters of the distribution during the search. The optimization was executed for 600 trials and distributed across 6 parallel workers. The first 60 evaluations were random startup trials to establish initial probability densities before transitioning to a search guided by the tree-structured Parzen estimator.

\subsection{5.0 eV O Scattering From a Smooth \ce{SiO2} Surface}\label{sec:BSF-30}

To evaluate the CCL kernel performance in high-velocity non-equilibrium conditions, we used molecular beam-surface scattering data of 5.0 eV \ce{O} atoms scattering from a smooth amorphous \ce{SiO2} layer. The \ce{SiO2} surface had a root-mean-square roughness $S_q < \qty{1}{\nano\meter}$ and was grown by exposing a siloxane-polyimide block-chain copolymer to a hyperthermal \ce{O}-atom beam~\cite{goto_atomic-oxygen_2025}. The experiments were conducted with the surface at room temperature without temperature control and, thus, the surface is expected to be covered with hydrocarbons and water. The experimental data were collected at  beam incidence angles of 30°, 45°, 60° and 70°. 

The best-fit CCL model parameters were found through the optimization algorithm detailed in Section~\ref{sec:comparison_MBEAM} and are shown in Table~\ref{tab:application_cases}. The best-fit distribution of $\alpha_n$ has a mean $\langle \alpha_n \rangle  = 0.72$ and is narrow with a small standard deviation. Conversely, the distribution of $\alpha_t$ has a lower mean $\langle \alpha_t \rangle  = 0.39$ and is extremely broad with a ratio between its standard deviation and its mean of $\approx 0.85$.  The mixing angles $\phi_{nt}$ and $\phi_{tt}$ are both sampled from broad distributions associated with concentration parameters well below unity. These optimal model parameters ($\kappa_{nt} < 1$, $\kappa_{tt} < 1$, $\sigma_{\alpha_t} > 1$) show that the model capabilities introduced in the CCL model were necessary to minimize the fitting residuals.  

\begin{table}[tb]
\caption{\label{tab:application_cases} Best-fit parameters used for the comparison with molecular beam experiments. The columns list the mean and standard deviations of the tangential and normal energy accommodation coefficients ($\alpha_n$ and $\alpha_t$), as well as the concentration parameters, $\kappa_{tt}$ and $\kappa_{nt}$, for the tangential-tangential and normal-tangential mixing angles.}
\begin{ruledtabular}
\begin{tabular}{lcccccc} 
\textrm{Parameter Set}&
\textrm{$\langle \alpha_n \rangle $}&
\textrm{$\langle \alpha_t \rangle $}&
\textrm{$\sigma_{\alpha_n}$}&
\textrm{$\sigma_{\alpha_t}$}&
\textrm{$\kappa_{tt}$}&
\textrm{$\kappa_{nt}$}\\
\colrule
\ce{O} + BSF-30 & 0.72 & 0.39 & 0.01 & 0.33 & 0.61 & 0.55 \\
\ce{Xe} + Pt(111) & 0.74 & 0.1 & 0.01 & 0.12 & 0.95 & 0.97 \\

\end{tabular}
\end{ruledtabular}
\end{table}

\begin{figure}[!htbp]  
    \centering
    \includegraphics[width=1\linewidth]{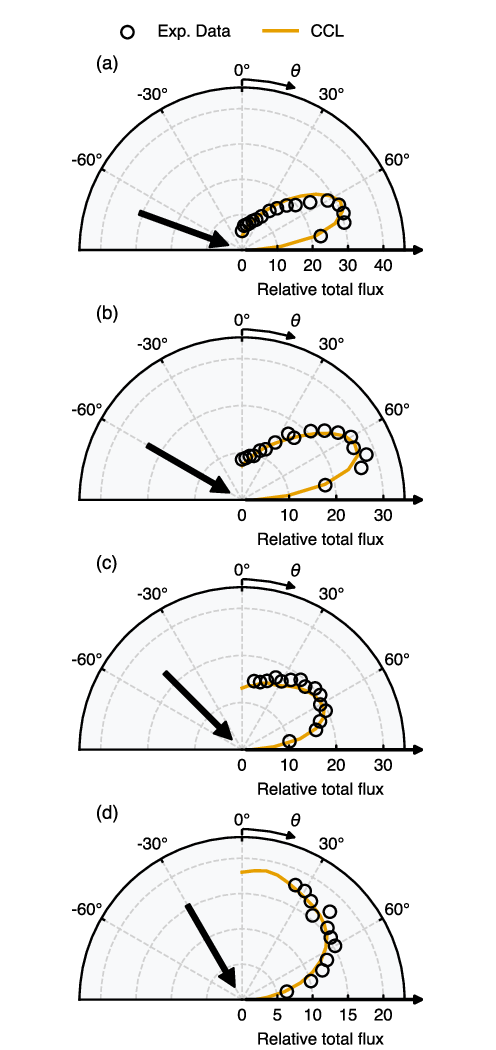} 
    \caption{Angular flux distributions for \ce{5 eV O + SiO2}, obtained experimentally (black circles) and with the best-fit CCL model (gold lines) for incident angles, $\theta_i$, equal to (a) \ang{70}, (b) \ang{60}, (c) \ang{45}, and (d) \ang{30}.}
    \label{fig:Flux_BSF-30} 
\end{figure} 

Figure~\ref{fig:Flux_BSF-30} shows angular flux distributions measured for 5 eV \ce{O} atoms scattering from amorphous \ce{SiO2} at different incident angles and the corresponding model best fits. The experimental data exhibit quasi-specular scattering for high $\theta_i$ characterized by a broad lobe centered at a superspecular or specular direction. The scattering lobe becomes broader with larger $\theta_i$ and is well approximated by a cosine distribution for $\theta_i = \ang{30}$.   The best-fit CCL model slightly overestimates the flux in subspecular directions for $\theta_i = \ang{70}$ while it slightly underestimates it for $\theta_i = \ang{45}$ and  $\theta_i = \ang{30}$. Overall, the best-fit CCL model predictions for the angular flux distribution show very good agreement with the experimental data.  

\begin{figure}[!htbp]  
    \centering
    \includegraphics[width=1\linewidth]{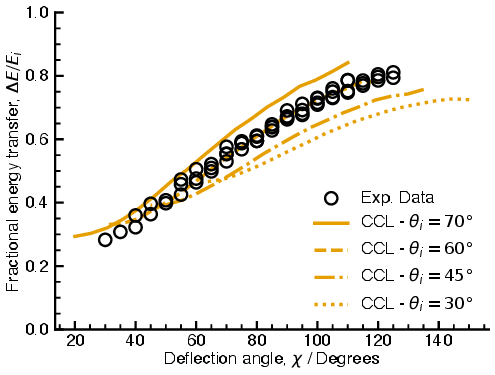}
    \caption{Average fractional energy transfer, $\langle \Delta E \rangle / \langle E_i \rangle = \langle E_i - E_f \rangle / \langle E_i \rangle $, as a function of the deflection angle, $\chi$, for \ce{5 eV O + SiO2} obtained experimentally (black circles) and with the best-fit CCL model (gold lines). The experimental data collapse into a single curve independent of $\theta_i$, while results of the CCL model are distinguished for  $\theta_i$ equal to \ang{70} (solid), \ang{60} (dashed), \ang{45} (dash-dot), and \ang{30} (dotted).}
    \label{fig:FET_BSF-30}  
\end{figure}  

Figure~\ref{fig:FET_BSF-30} shows the average fractional energy transfer, $\langle E_i - E_f \rangle / \langle E_i \rangle = \langle \Delta E \rangle / \langle E_i \rangle$, as a function of the deflection angle measured for 5 eV \ce{O} atoms scattering from the \ce{SiO2} surface. The measured data collapse into a single curve independent of $\theta_i$  when plotted as a function of the deflection angle. This behavior is indicative of scattering in the structure regime and a consequence of non-negligible corrugation of the gas-surface potential energy surface~\cite{rettner_angular_1991,goto_atomic-oxygen_2025}. The output of the best-fit model agrees reasonably well with the measured data,  particularly for moderate values of $\theta_i$. For $\theta_i = \ang{70}$, the model overpredicts the amount of energy transferred to the surface while the opposite occurs for $\theta_i = \ang{30}$. Unlike the experimental data, the shape of the energy transfer curves is not similar for all $\theta_i$, with a clear increase in the slope of the energy transfer curve for large incident angles.  Nonetheless, the maximum difference between the measured and predicted values is lower than 0.1 for all available measurements. Thus, the best-fit model CCL models captures the main trends in the experimental data.

\subsection{Xe Scattering From Pt(111) at Different Incident Energies}\label{sec:Rettner}
Here, we evaluate the capability of the CCL model to describe the scattering dynamics as the incident beam energy changes from thermal ($c=\mathcal{O}(1)$) to hyperthermal ($c=\mathcal{O}(10)$) by using molecular beam-surface scattering data for Xe scattering from a clean Pt(111) surface maintained at $\qty{800}{\kelvin}$~\cite{rettner_angular_1991}. Data were collected at beam incidence angles of 30° and 45° at six incident energies $E_i \in \{0.5, 1.17, 2.4, 4.0, 6.8, 14.3\}\,\mathrm{eV}$, corresponding to  $\norm{\vec{c}}$ ranging between $2.7$ and $14.4$.

The best-fit CCL model parameters  are shown in Table~\ref{tab:application_cases}. The best-fit $\alpha_n$ distribution has mean $\langle \alpha_n \rangle  = 0.74$ and is extremely narrow with $\sigma_{\alpha_n} = 0.01$.  The distribution of $\alpha_t$ is positively skewed with heavy tails with a mean $\langle \alpha_n \rangle  = 0.1$ and standard deviation $\sigma_{\alpha_n} = 0.12$. The mixing angles $\phi_{nt}$ and $\phi_{tt}$ are both sampled from distributions that are significantly narrower than for the 5 eV \ce{O} + BSF-30 dataset, as indicated by values of $\kappa_{tt}$ and $\kappa_{nt}$ closer to 1. Nonetheless, the width of these distributions still affects the scattering dynamics and, thus, similar to the dataset for 5 eV \ce{O} + \ce{SiO2}, the dataset for \ce{Xe} + \ce{Pt(111)} is better reproduced with the capabilities introduced in the CCL model.

\begin{figure}[!htbp]  
    \centering
    \includegraphics[width=1\linewidth]{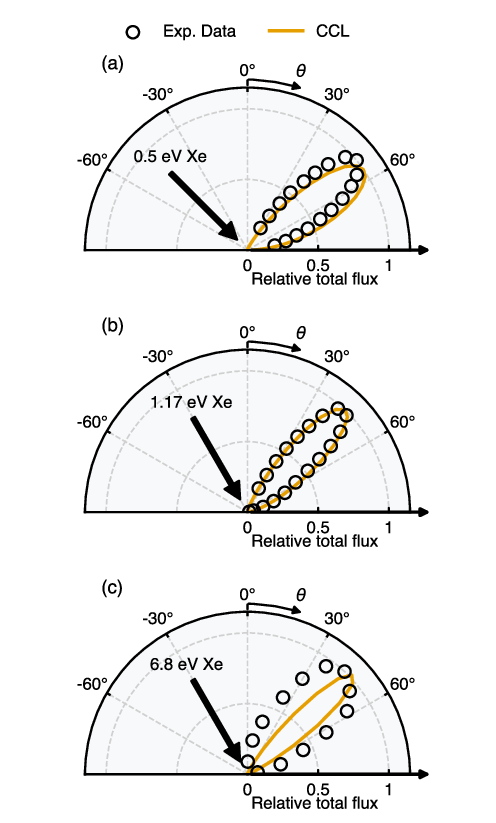}
    \caption{Angular flux distributions for \ce{Xe + Pt(111)}  obtained experimentally (circles) and with the best-fit CCL model (lines) for incident beam energies (a) 0.5 eV, (b) 1.17 eV, and (c) 6.8 eV. The incident angles are  $\theta_i = \ang{45}$ for (a) and $\theta_i = \ang{30}$ for (b) and (c).}
    \label{fig:Flux_Rettner} 
\end{figure}  

Figure~\ref{fig:Flux_Rettner} shows  angular flux distributions measured for the \ce{Xe + Pt(111)} system at different incident angles and incident energies, together with the corresponding model best fits. For these data, the relative magnitudes of the angular flux distributions are not available, which prevents comparison of the magnitude of the angular flux distributions  between incident angles. Therefore, for each incident angle, the experimental angular flux distributions and the corresponding CCL model predictions were both normalized to a maximum of one.  The experimental data exhibit quasi-specular scattering for all incident beams with a narrow lobe centered in a slightly supersecular direction.  The best-fit CCL model overestimates the lobe peak position for $\theta_i = \ang{45}$ and  $E_i = \qty{0.5}{\electronvolt}$ but reproduced the lobe breadth correctly. The model shows good agreement with the data for the intermediate energy $E_i = \qty{1.17}{\electronvolt}$, but the fit degrades at the higher incident energy of 6.8 eV, with the model significantly underestimating the lobe breadth. When the fit is restricted to high-energy data, the CCL model is capable of fitting the corresponding angular flux distribution. Thus, the  CCL model can capture the angular flux distributions of a single scattering regime, but not both simultaneously.

The breadth of the scattered lobes was measured as a function of the incident angle and incident energy~\cite{rettner_angular_1991}. It was observed that the lobe breadth initially decreases with incident energy, reaches a minimum width at an incident energy which depends on the incident angle, and then increases again to widths that can be larger than those measured at thermal incident energies. The CCL model cannot capture this behavior; a decrease of the lobe breadth with increasing beam incident energy is observed for all tested model parameters.  This model limitation is important and prevents the current formulation of the CCL model from accurately modeling the transition from the thermal scattering regime to the structure scattering regime.  Nonetheless,  the CCL model still presents advantages with respect to the CL model. For the CCL model, the lobe breadth approaches a finite limit as incident energies increase, while for the CL model it continues to narrow toward zero. 

\begin{figure}[!htbp] 
    \centering
    \includegraphics[width=1\linewidth]{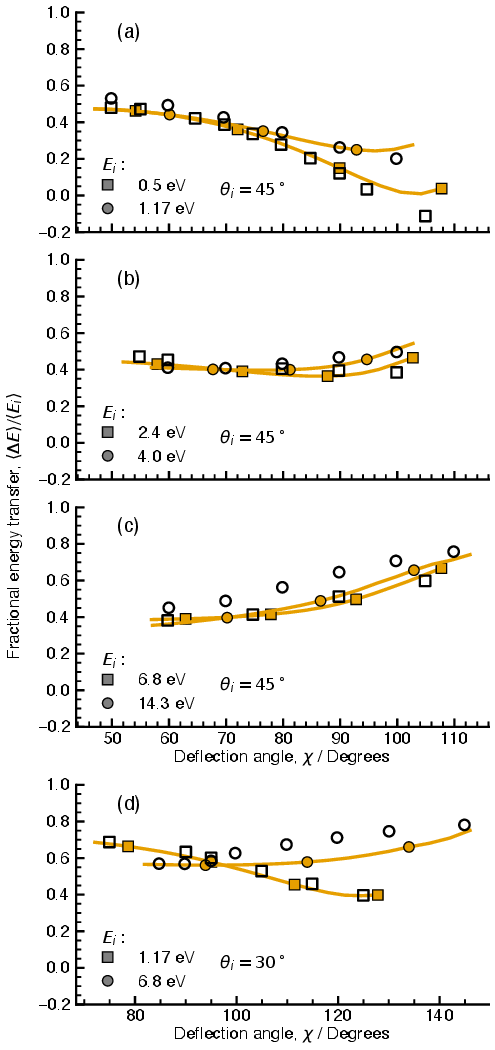}
    \caption{Average fractional energy transfer as a function of the deflection angle for \ce{Xe + Pt(111)} obtained experimentally (black hollow shapes) and with the best-fit CCL model (gold filled shapes) for different incident angles and incident beam energies.}
    \label{fig:FET_Rettner}
\end{figure}  

Figure~\ref{fig:FET_Rettner} shows the average fractional energy transfer as a function of the deflection angle measured for the \ce{Xe + Pt(111)} system for multiple incident angles and beam energies. Figure~\ref{fig:FET_Rettner}(a) shows the fractional energy transfer for low beam energies $E_i = \qty{0.5}{\electronvolt}$ and $E_i = \qty{1.17}{\electronvolt}$ for $\theta_i = \ang{45}$.  The data show decreasing  \(\langle \Delta E \rangle / \langle E_i \rangle\) as $\chi$ grows consistent with scattering in the thermal regime~\cite{rettner_angular_1991}.  The CCL model agrees well with the data for small and moderate deflection angles, but the curve \(\langle \Delta E \rangle / \langle E_i \rangle\) exhibits an inflection for high deflection angles that absent from the experimental data. While this behavior is undesirable, the discrepancy occurs at final angles for which the scattered flux is low, and the fits should thus capture the scattering dynamics of most of the scattered particles. For intermediate beam energies of $E_i = \qty{2.4}{\electronvolt}$ and $E_i = \qty{4.0}{\electronvolt}$ (Figure~\ref{fig:FET_Rettner}(b)), the energy transfer curves are mostly horizontal, but the sign of the slope, $d(\langle \Delta E\rangle/\langle E_i\rangle)/d\chi$, changes between the two incident energies. The CCL fits agree well with the data, although the curve inflection for high deflection angles remains for $E_i = 2.4$ eV. For high incident energies $E_i = \qty{6.8}{\electronvolt}$ and $E_i = \qty{14.3}{\electronvolt}$, the energy transfer shows a positive slope with deflection angle for both energies consistent with scattering in the structure regime,  with higher energy transfer measured for $E_i = \qty{14.3}{\electronvolt}$. The CCL model captures the slope of the data well but cannot reproduce the higher energy transfer observed for $E_i = \qty{14.3}{\electronvolt}$.  Figure~\ref{fig:FET_Rettner}(d) shows data for the thermal and structure regime ($E_i = \qty{1.17}{\electronvolt}$ and $E_i = \qty{6.8}{\electronvolt}$) for $\theta_i = \ang{30}$.  The data show a reversal in the sign of the energy transfer slope consistent with scattering that transitions from the thermal scattering regime to the structure scattering regime. The CCL model captures this sign reversal well, although with moderate quantitative differences of energy transfer for the high beam energy case. 

\subsection{Discussion}\label{sec:discussion}

The capability of the CCL model to fit scattering data for the \ce{O + SiO2} system was notable. The data are measured at a single incident energy $E_i = \qty{5.0}{\electronvolt}$ and different incident angles and are thus highly relevant for the aerodynamics of high-altitude spacecraft. The angular flux distribution fits reproduced the experimental data remarkably well, while the energy transfer was well approximated. However, moderate deviations from the experimental data were observed for high and low incident angles and the CCL model  was not able to perfectly reproduce The experimental data collapse into a single curve when plotted as a function of $\chi$, regardless of $\theta_i$.  This limitation is not inherent to the CCL model, as nearly overlapping curves (within the spread of the data) could be obtained at the cost of poorer fits of angular flux distributions.  However, the impossibility of perfectly fitting energy transfer in the structure scattering regime while accurately fitting angular flux distributions remains a limitation of the model. 

In future work, we will explore whether imposing correlations between the distributions of model parameters can remove this limitation. Imposing these correlations will introduce additional fitting parameters and make the model more flexible, without significantly increasing computational cost.  For example, normal energy transfer can be positively correlated with normal-tangential mixing or tangential energy transfer can be positively correlated with tangential-tangential mixing to achieve more flexible, albeit less parsimonious, model formulations. Additionally, we plan to evaluate the model more stringently under high-velocity scattering conditions by fitting molecular beam-surface scattering  measurements or molecular dynamics results which include data out of the plane defined by the surface normal and the incident beam ($c_{t2} \neq 0$)~\cite{jorge_modeling_2025,jorge_inelastic_2026,schutte_machine_2025}. 

The \ce{Xe + Pt(111)} dataset is an exceptionally stringent test of the CCL model fitting capabilities. In the thermal regime, the CCL model captured the measured angular flux distributions, reproduced the slope change in energy transfer versus deflection angle, and provided good approximations of the energy transfer values. However, this dataset also revealed  important shortcomings of the model. The first shortcoming is the inability of the model to capture the lobe narrowing and subsequent broadening measured with incident energy, with the model exhibiting a monotonically decreasing lobe breadth. Although important from a fundamental perspective, this limitation may have limited impact on some of the physical systems for which scattering with different incident energies is relevant. Consider, for example, the scattering of atmospheric molecules inside a concentrator for a mass spectrometer used aboard a spacecraft~\cite{murray_gassurface_2017,xu_gas_2023}. Molecules enter the concentrator with high velocities and a narrow range of incident angles and velocity magnitudes, but both the incident angle and the incident energy will change through successive collisions with the concentrator walls. Thus, it would be expected that the \ce{Xe + Pt(111)} dataset reproduces scattering dynamics relevant to this problem. However, depending on the molecular flux impinging the internal surfaces of the concentrator, its internal surfaces can be covered with adsorbates. Although structure-regime scattering persists for adsorbate-covered surfaces ~\cite{goto_atomic-oxygen_2025,minton_utility_2021}, these surfaces exhibit cosine-like angular flux distributions at thermal energies~\cite{bernasek_molecular_1974,engel_molecular_1978,campbell_molecular_1981}. By contrast, clean surfaces exhibit narrow lobes at thermal energies, such as those shown in Fig.~\ref{fig:Flux_Rettner}. Therefore, for these applications, formulating a scattering model for which the fraction of diffusively scattered particles is a function of the incident velocity magnitude (or of its normal component) may be more appropriate than a model which strictly captures the transition from the thermal to structure scattering regimes observed on clean surfaces. The Epstein model allows prescribing a velocity dependent accommodation coefficient which controls the weight of specular and diffuse reflections, while still satisfying all fundamental scattering kernel constraints in Section~\ref{sec:Kernel_constraints}~\cite{epstein_model_1967}. In future work, we will adapt the Epstein model to produce a model which is a linear combination of the diffuse and the CCL kernels weighted by an accommodation factor that depends on incident velocity. 

The other important shortcoming revealed by the \ce{Xe + Pt(111)} dataset is that the model cannot capture the shift in energy transfer occurring for different incident energies in the structure scattering regime. This limitation persisted even when the fitting was restricted to data exclusively in the structure scattering regime. While we were able to capture the shift in energy transfer by increasing the accommodation coefficients with higher incident energy,  doing so results in the model not necessarily satisfying the reciprocity condition. The practical consequences of this limitation for the concentrator application are unclear, as it is unknown if such a shift occurs for the relevant incident energies. Specifically, it is not known whether a significant shift in energy transfers occurs below orbital velocity (5 eV O atoms and 9 eV \ce{N2} molecules), or if the slope changes similarly that observed for 6.8 eV Xe and 4.0 eV Xe. The former cannot be captured by the model, while the former can. Thus, additional data must be collected for these energies to evaluate the suitability of applying the model in these scenarios. Nevertheless, in the interest of having a general and capable model, the possibility of introducing energy dependent model parameters such as energy accommodation coefficients and mixing angle distributions will be investigated in future work.  

Despite the limitations mentioned above, the CCL model is able to capture many important trends in the experimental datasets used here. The model is extremely flexible and can be extensively modified in future model iterations. Examples of such alterations include adopting different of distributions of model parameters, both for the accommodation coefficients or the mixing angles, prescribing correlations within and between accommodation coefficients and mixing angles, and blending the CCL model with a diffuse model with an energy dependent weight. The matrix formalism presented here provides a general framework for deriving scattering kernels through the prescription of drift and covariance matrices satisfying Eqs.~\eqref{eq:reciprocity_params}--\eqref{eq:Schur_complement}. This framework can thus be used to derive scattering kernels that differ substantially from the one proposed here. Because of this flexibility, the good agreement with experimental data, its ease of implementation and low computational cost, we believe that the new CCL model is well-suited for modeling  satellite aerodynamics with Monte Carlo calculations. 


\section{Concluding Remarks}\label{sec:conclusions}
In this work, we proposed a generalization of the CL model capable of reproducing high-velocity gas-surface scattering dynamics while maintaining strict satisfaction of the normalization and reciprocity constraints.  The generalization proposed here relaxes two assumptions of the CL model which make it unsuitable to model high-velocity gas-surface scattering dynamics: the assumption of constant accommodation coefficients and the assumption of independence of velocity components. First, the accommodation coefficients of the new CCL model are taken as random variables with prescribed probability distributions. This modification allows broadening the velocity distribution of each scattered velocity component and introduces two model parameters which control the variance of velocity components. Second, we introduced a matrix formalism which allows prescribing correlations between different components of the incident and scattered velocities. The matrix adopted in this work is a product of two stochastic matrices each depending on a random mixing angle sampled from prescribed distributions.  The resulting CCL model has six model parameters instead of the two model parameters of the CL kernel. We evaluated the effect of each model parameter on the velocity distributions of scattered molecules and observed that each velocity component can be broadened trough coupling with other incident velocity components or through selection of broad distributions for accommodation coefficients. Importantly, the formalism detailed here is general and can be used to derive different models from the one proposed here, while guaranteeing satisfaction of the fundamental kernel constraints of reciprocity, normalization, and positivity.   

The capability of the CCL model to reproduce high-velocity scattering and the transition from high- to low-velocity scattering on smooth surfaces was evaluated by comparison with literature data from molecular beam-surface scattering experiments. The model showed good agreement with data measured for \ce{5 eV O + SiO2}, reproducing the angular flux distributions and the main trends of energy transfer. However, unlike the experimental data, the energy transfer predicted by the model as a function of the deflection angle did not collapse into a single curve independently of incident angle, highlighting a limitation of the model. Additionally, we evaluated the capability of the model to fit data for the transition from the thermal scattering regime to the structure scattering regime. This comparison  revealed that the model's ability to capture angular flux distributions is restricted to a single scattering regime. This limitation is due to the inability of the model to capture lobe narrowing and subsequent broadening with increasing incident energy.  The model can capture major trends in energy transfer in both the thermal and structure regimes simultaneously, however, it could not capture the increase in energy transfer occurring with higher incident energy in the structure regime. 

Future work will is needed to test the model with more stringently with out-of-plane scattering measurements. Furthermore, we will address the current limitations of the model through the implementation of correlations between model parameters, the inclusion of a fraction of diffusely scattered particles which depends on incident beam energy, and the investigation of energy dependent accommodation coefficients. Despite its current limitations, the model's  good agreement with the high-velocity scattering data for \ce{5 eV O + SiO2} makes it well-suited for implementation in direct simulation Monte Carlo to provide more accurate estimates of the aerodynamic forces acting on high-altitude spacecraft, such as satellites operating in very low Earth orbits.

\section*{Acknowledgements}
This work was supported by the U.S. Defense Advanced Research Projects Agency (Cooperative Agreement No. HR0011-25-2-0008). Gemini 3.1 Pro was used for assistance with code development, algebraic manipulation and in the exploration of tentative gas-surface scattering model formulations. In particular, it was applied to simplified test cases to evaluate preliminary approaches to imposing correlations between  vector components. These approaches included elliptical and Archimedean copulas, Gaussian mixture models, and the quadratic form in fictitious velocity space adopted in this work. In all instances of artificial intelligence use, the authors examined and derived  every mathematical step independently, and, thus, take full responsibility for the content of this work.

\section*{Appendix A — Derivation of the CL Kernel Based on the Matrix Formalism}
The Gaussian matrix formalism detailed in Section~\ref{sec:matrix_formalism} can be used to derive the CL kernel. To achieve this, only two assumptions are required. First, we assumed that velocity components are independent, i.e., $ f(c_i) = \mathcal{F}(f(c_i'))$. This is achieved by imposing that $\mat{Q_c}$ and $\mat{Q_{cc'}}$ are diagonal matrices as $\mat{Q_c} = \text{diag}(q_i)$ and $\mat{Q_{cc'}} = \text{diag}(s_i)$. Second, we prescribe that the mean scattered velocity in direction $i$  is related to the mean incident velocity by a scaling factor $\sigma_i$, as  $(1-\sigma_i{c'_i}$. Thus, the drift matrix reads  $\vec{D} = (1-\sigma_i) = \sqrt{1-\alpha_i}$ with accommodation coefficients for momentum, $\sigma_i$, or kinetic energy, $\alpha_i$. The relationship between the momentum and energy accommodation coefficients is discussed in Appendix B.   

The normalization condition, Eq.~\eqref{eq:Schur_complement}, reads $\mat{Q_c} + 2\mat{I} =  \mat{Q_{cc'}}\, \mat{Q_{c}}^{-1}\,\mat{Q_{cc'}}^T$. Substitution of the diagonal matrices yields 
\begin{equation}\label{eq:s_i}
q_i + 2 = s_i \frac{1}{q_i}s_i  \quad \text{or} \quad  s_i^2 = q_i^2 + 2q_i.    
\end{equation}
$\mat{Q}$ being positive definite implies that the eigenvalues of $\mat{Q_c}$ need to be positive. For a diagonal matrix, the eigenvalues are the diagonal entries themselves which imposes $\lambda_i = q_i > 0$.

We now deal with the second assumption. We defined the drift matrix as $\vec{D} = (1-\sigma_i) $. However, the drift matrix was defined by Eq.~\eqref{eq:drift_matrix_from_Q} as dependent on the full precision matrix as $(\mat{{Q_c} + 2\mat{I}})^{-1}\mat{{Q}_{cc'}}$. Equating both expressions yields
\begin{equation*}
    (\mat{{Q_c} + 2\mat{I}})^{-1}\mat{{Q}_{cc'}} = (1-\sigma_i).
\end{equation*}
We want to express the  positive variable $q_i > 0$ as a function of $\sigma_i$ 
\begin{equation*}
(q_i + 2)^{-1} s_i = 1 - \sigma_i.
\end{equation*}
To solve for $q_i$, we square both sides of the governing equation $$\frac{s_i^2}{(q_i + 2)^2} = \frac{q_i(q_i + 2)}{(q_i + 2)^2} = (1 - \sigma_i)^2.$$ 
Because $q_i > 0$, the term $q_i + 2$ is positive and non-zero, allowing us to simplify the fraction:$$\frac{q_i}{q_i + 2} = (1 - \sigma_i)^2$$Given the constraint $q_i > 0$, the left-hand side is strictly bounded between $0$ and $1$. Consequently, the right-hand side must satisfy $0 < (1 - \sigma_i)^2 < 1$. Taking the square root of this inequality reveals the two valid domains for $\sigma_i$, corresponding to the two branches of $s_i$:
\begin{itemize}
    \item Positive Branch ($s_i > 0$, specular to diffuse): $0 < 1 - \sigma_i < 1 \implies \sigma_i \in (0, 1)$
    \item Negative Branch ($s_i < 0$, diffuse to backscattering): $-1 < 1 - \sigma_i < 0 \implies \sigma_i \in (1, 2)$
\end{itemize}
$q_i$ can be isolated to yield $$q_i = \frac{2(1 - \sigma_i)^2}{\sigma_i(2 - \sigma_i)}.$$
The variance of the conditional distribution is defined by Eq.~\eqref{eq:covariance_from_Q} as
$$\mat{\Sigma_{out|in}} = (\mat{Q_c + 2\mat{I}})^{-1} = \frac{1}{q_i + 2} = \frac{\sigma_i(2-\sigma_i)}{2}\mat{I} = \frac{\alpha_i}{2}\mat{I},$$
where we have used the fact that  $\mat{Q_c} = \text{diag} (q_i) $
The analytical formula of the kernel for a given velocity component $i$ is obtained directly from the matrix sub blocks of $H$ using identities for a Gaussian distribution~\cite{bishop_pattern_2006}
$$\begin{aligned}
K(\vec{c} \rightarrow \vec{c}') &= \sqrt{\frac{\det(\mat{Q}_c + 2\mat{I})}{(2\pi)^d}}  \times \\
&  \quad  \exp\left[ -\frac{1}{2} \left( \vec{c} - \vec{\mu}_{\vec{c}| \vec{c}'} \right)^T (\mat{Q}_c + 2\mat{I}) \left( \vec{c} - \vec{\mu}_{\vec{c}|\vec{c}'} \right) \right] \\
&= \prod_{i=1}^d \frac{1}{\sqrt{\pi \sigma_i(2-\sigma_i)}} \exp \left( -\frac{(c_i - (1-\sigma_i)c_i')^2}{\sigma_i(2-\sigma_i)} \right)\\
&= \prod_{i=1}^d \frac{1}{\sqrt{\pi \alpha_i}} \exp \left( -\frac{(c_i - \sqrt{1-\alpha_i}c_i')^2}{\alpha_i} \right).
\end{aligned}$$

\section*{Appendix B — Relationship Between Energy and Momentum Accommodation in the CL kernel}
Here, we explore the relationship between the energy accommodation coefficient, $\alpha$, and the momentum accommodation coefficient, $\sigma$, in a given direction $i$.  Accommodation coefficients are defined in terms of the flux of a given flow quantity, $\Phi(Q)$, carried by particles before and after they interact with a surface as
\begin{equation}
    \alpha_Q  = \frac{\Phi'(Q) -\Phi(Q)}{\Phi'(Q) -\Phi_w(Q)} 
\label{eq:accommodation_coeff_general}
\end{equation}
where $$\Phi(Q) = \int Q(\vec{c})|c_n| f(\vec{c}) d\vec{c}$$ is integrated over the respective velocity half-spaces ($c_n' < 0$ for incident and $c_n > 0$ for scattered quantities). 

Setting $Q = \lVert \vec{c} \rVert^2/2$ and normalizing by the number flux yields the flux weighted average kinetic energy simplifying Eq.~\eqref{eq:accommodation_coeff_general} to the standard energy accommodation coefficient
\begin{equation}
    \alpha = \frac{E' - E}{E' - E_{w}},
\end{equation}
where $E'$, $E$, and $E_w$ represent the flux weighted incident, scattered, and wall-state kinetic energies, respectively.

This relationship can also be decoupled into specific spatial components (where $i$ denotes either the tangential or normal direction)
$$\alpha_i = \frac{E'_i - E_i}{E'_i - E_{w,i}} $$
However, because the normal velocity is restricted to a half-space $(0,\infty)$, the formal relationship between momentum and energy differs between the normal and tangential components.

\subsection*{Tangential Component}
The expected tangential kinetic energy of the scattered particle is calculated from the mean velocity and thermal variance: $E_t = k_B T_w (\langle c_{t} \rangle^2 + \operatorname{Var}(c_{t}))$. In a 1D full-space domain, a gas in equilibrium has zero mean velocity but a thermal variance of $\frac{1}{2}$. Thus, the equilibrium wall energy is purely thermal: $E_w = \frac{1}{2} k_B T_w$. The CL scattering kernel specifies these moments as a function of the incident velocity $c_{t}'$ and the momentum accommodation  as $\sigma_t$$$ \langle c_{t} \rangle = (1-\sigma_t)c_{t}' $$$$ \operatorname{Var}(c_{t}) = \frac{\sigma_t(2-\sigma_t)}{2}.$$
Substituting these moments into the expression for the energy transfer ($E'_t - E_t$) yields
\begin{equation}
\begin{split}
    E'_t - E_t & =  k_B T_w \left[ c_t'^2 - \left( (1-\sigma_t)^2 c_t'^2 + \frac{\sigma_t(2-\sigma_t)}{2} \right) \right]  \\
    & = \sigma_t(2-\sigma_t) (E' - E_{w,t}).
\end{split}
\end{equation}
Dividing this by $(E - E_{w,t})$ cancels the thermal terms entirely, yielding the relationship:$$ \alpha_t = \sigma_t(2-\sigma_t) \implies \sqrt{1-\alpha_t} = (1-\sigma_t) \text{ for } \sigma_t < 1$$

Note that this relationship is particular of the CL kernel. The Maxwell kernel, for example, imposes $\sigma_t = \alpha_t = \alpha$.

\subsection*{Normal Component}
For the normal velocity component,  $c_n$, we defined fictitious velocity variables ($c_{n1}$ and $c_{n2}$) over a symmetric full-space $(-\infty, \infty)$. The physical normal velocity is constructed from their root-sum-square$$ c_n^2 = c_{n1}^2 + c_{n2}^2.$$
Because $c_{n1}$ and $c_{n2}$ operate in a full-space, they behave identically to tangential components and can be assigned a fictitious momentum accommodation coefficients, $\sigma^*$. Applying the tangential derivation, their fictitious energy accommodation is defined as $\alpha^* = \sigma^*(2-\sigma^*)$. Because kinetic energy maps linearly across this transformation ($E_n \propto c_n^2 = c_{n1}^2 + c_{n2}^2$), the macroscopic normal energy accommodation $\alpha_n$ is equal to the fictitious energy accommodation. This transformation correctly dictates that the fully accommodated reflected normal energy is the sum of two $\frac{1}{2} k_B T_w$ fictitious thermal variances and equal to $k_B T_w$.

\section*{Appendix C — Motivation for the Choice of $\beta$}
Our choice of $\beta$ was motivated by two criteria. First, we wanted to ensure the positive definiteness of the covariance matrix. Second, we wanted to decouple, to the extent possible, energy accommodation from velocity component mixing. In order for $\tilde{\mat{\Sigma}} \succ 0$, the magnitude of the eigenvalues $\lambda_i$ needs to be smaller than one. The eigenvalues of $\mat{M}_{4D}$ are given by Eq.~\eqref{eq:eigenvalues} as
\begin{equation}
    \begin{split}
        \lambda_\pm ={} & \frac{\cos(\phi_{nt})(\mu_t-\mu_n)}{2} \\
        & \pm \frac{\sqrt{\cos^2(\phi_{nt})(\mu_t+\mu_n)^2
        + 4\beta^2\sin^2(\phi_{nt})}}{2}.
    \end{split}
\end{equation}
The largest eigenvalue magntiude can be obtained by setting $A = |\mu_t -\mu_n|$ and $x = |\cos(\phi_{nt})|$ resulting in the inequality
\begin{equation}
    \frac{x A + \sqrt{x^2 (\mu_t + \mu_n)^2 + 4\beta (1-x^2)}}{2} < 1.
\end{equation} 
The expression can be squared and results in 
\begin{equation}
    x^2 (\mu_t + \mu_n)^2 + 4\beta (1-x^2) < (2-x A)^2.
\end{equation}
which can be simplified as
\begin{equation}\label{eq:final_eigenbounds}
    x^2 (\mu_t\mu_n - \beta^2) + x|\mu_t - \mu_n| + \beta^2 - 1 < 0.
\end{equation}
For $\beta^2 \leq \mu_t\mu_n$, Eq.~\eqref{eq:final_eigenbounds} is convex and its maximum is at the extremes, $x = 0$ and $x = 1$.  At $x = 0$, $\beta^2 -1 < 0$ is satisfied because $\beta^2 < \mu_t\mu_n < 1$. At $x = 1$,  $ \mu_t\mu_n + \mu_t - \mu_n < 1$ is also satisfied since $0<\mu_t< 1$ and $0<\mu_n< 1$. Thus, choosing $\beta = \sqrt{\mu_t \mu_n}$ guarantees that the eigenvalues of $\mat{M}_{4D}$, $\lambda_i$, have magnitude below 1 and that $\tilde{\mat{\Sigma}} \succ 0$.

Finally, we discuss the effects of the choice of $\beta$ on energy accommodation. The scattered energy magnitude is not affected by the tangential-tangential rotation matrix. Thus, here we focus on the transformation 
\begin{equation}\label{eq:scaling_matrix_app}
    \begin{pmatrix} c_{t1} \\ c_{t2} \\ c_{n1} \\ c_{n2}  \end{pmatrix} = \begin{pmatrix} \mu_t \cos(\phi_{nt}) \mat{I}_2& \beta \sin(\phi_{nt})\mat{I}_2 \\ \beta \sin(\phi_{nt}) \mat{I}_2 &  -\mu_n \cos(\phi_{nt}) \mat{I}_2\end{pmatrix} \begin{pmatrix} c'_{t1} \\ 0 \\ c'_{n}\cos\psi \\ c'_{n}\sin{\psi} \end{pmatrix}.
\end{equation}
Squaring and adding the components of $\vec{c}$ yields
\begin{equation}\label{eq:final_energy}
    \begin{aligned}
    \lVert \vec{c} \rVert^2 =& c'^2_{t1}(\mu_t^2\cos^2(\phi_{nt}) + \beta^2 \sin^2(\phi_{nt})) \\
    & + c'^2_{n}(\mu_n^2\cos^2(\phi_{nt}) + \beta^2 \sin^2(\phi_{nt}))  \\
    & + c'_{t1} c'_{n} \beta (\mu_t - \mu_n)\sin(2\phi_{nt}) \cos(\psi).
    \end{aligned}
\end{equation}
Averaging over the uniform random phase, $\psi$, makes the third term of Eq.~\eqref{eq:final_energy} vanish. For $\mu_t \neq \mu_n$, no choice of $\beta$ results in a mean scattered energy independent of $\phi_{nt}$. For $\mu_t = \mu_n = \mu$, the expression simplifies and the scattered energy is independent of $\phi_{nt}$ if and only if $\beta^2 = \mu^2$. The angle $\phi_{nt}$ thus only redistributes energy between the
normal and tangential components, while $\mu$ alone controls the degree of energy accommodation.  An additional consequence of setting $\beta = \sqrt{\mu_t \mu_n}$ is that for $\mu_t = \mu_n$ the covariance matrix $ \mat{\tilde{\Sigma}}$ is independent of $\phi_{nt}$ and equal to 
\begin{equation}
    \mat{\tilde{\Sigma}} =  \frac{1}{2}(\mat{I} -\mat{M^2_{4D}}) = \frac{1- \mu^2}{2} \mat{I}.
\end{equation}

Overall, the choice $\beta = \sqrt{\mu_t\mu_n}$ guarantees
$\tilde{\mat{\Sigma}} \succ 0$ for all $0 < \mu_t, \mu_n < 1$ and decouples energy accommodation from the scattering angle when $\mu_t = \mu_n$. For unequal accommodation coefficients $\mu_t \neq \mu_n$ and $\beta = \sqrt{\mu_t \mu_n}$, the scattered energy reads
\begin{equation}
    \lVert \vec{c} \rVert^2 = c'^2_{t1}\mu_t^2 + c'^2_{n}\mu_n^2  +   \sin^2(\phi_{nt}) (\mu_n - \mu_t) (\mu_t c'^2_{t1} - \mu_n c'^2_{n}).
\end{equation}
The scattered energy depends on $\phi_{nt}$ and can increase or decrease with $\phi_{nt}$ (relative to the case $\phi_{nt} = 0$) depending on the relative magnitude of each velocity component as well as the relative magnitude of $\mu_t$ and $\mu_n$. 
\section*{Appendix D — Cosine Scattering and Motivation for the choice $p(\phi_{nt}|\kappa_{nt})$}

Here, we show that our choice for the distribution of normal-tangential mixing angles, $p(\phi_{nt}|\kappa_{nt})$ allows modeling of cosine scattering with incomplete accommodation when $\kappa_{tt} = \kappa_{nt} = 0$ and when $\alpha_t = \alpha_n$.  To simplify the problem and without loss of generality, consider that the incident velocity vector is $\vec{c'} = (c'_t, 0, c'_n)$.  Additionally, consider $\mu_t = \mu_n = \mu$ so that the kinetic energy of the scattered molecule is independent of $\phi_{tt}$ and $\phi_{nt}$ and equal to $\lVert \vec{c} \rVert^2 = \mu \lVert \vec{c}' \rVert^2$. Non-unity accommodation cosine scattering is retrieved only for $\mu_t = \mu_n$.

A cosine scattering distribution is retrieved if scattered velocities satisfy two conditions: the  polar angle $\theta = \arccos(\frac{c_n}{\lVert \vec{c} \rVert})$ follows the distribution $ p(\theta)=\sin(2\theta)$, and the azimuthal angle $\varphi = \arctan(\frac{c_{t2}}{c_{t1}})$ is uniformly distributed $\mathcal{U}(-\pi, \pi)$. The average scattered velocities are then obtained based on the drift matrix $\mat{D}$ which operates on the incident fictitious velocity vector $\vec{c'} = (c'_t, 0, c'_n\cos(\psi), c'_n\sin(\psi))$, where $\psi\sim \mathcal{U}(-\pi, \pi) $.

Let us first deal with the scattered azimuthal angle $\varphi$.  If $\varphi \sim \mathcal{U}(-\pi, \pi)$ then $\tan(\varphi)$ follows a cauchy distribution $f_{c} = \frac{1}{\pi(1+x^2)}$. Thus, we need to show that the ratio $\frac{c_{t2}}{c_{t1}}$ follows a Cauchy distribution. Development of $\vec{c} = \mat{R_{4D}}\mat{M_{4D}} \vec{c'}$ yields
\begin{equation}
    \begin{aligned}
        c_{t1} =& \mu \lVert \vec{c'} \rVert  (\cos(\phi_{nt})\cos(\phi_{tt})\sin(\theta') + \\ 
        & \sin(\phi_{nt}) \cos(\psi - \phi_{tt})\cos(\theta')),\\
        c_{t2} =& \mu \lVert \vec{c'} \rVert  (-\cos(\phi_{nt})\sin(\phi_{tt})\sin(\theta') + \\ 
        & \sin(\phi_{nt}) \sin(\psi - \phi_{tt})\cos(\theta')).
    \end{aligned}
\end{equation} 
where we have used $c'_{t1} = \lVert \vec{c'} \rVert \sin(\theta')$ and $c'_{n} = \lVert \vec{c'} \rVert \cos(\theta')$. Thus, $\tan(\varphi) =c_{t2}/c_{t1} = A(\phi_{nt},\phi_{tt},\psi)$. We first compute $p(A \mid \phi_{nt},\psi)$ as
\begin{equation}
    p(A \mid \phi_{nt},\psi) = 2 p(\phi_{tt}) \left|\frac{\partial \phi_{tt}}{\partial A}\right|.
\end{equation}
where the factor 2  arises due to the existence of two roots for $A(\phi_{tt}) = a$ in $\phi_{tt} \in (0,2\pi)$.  $\left|\frac{\partial \phi_{tt}}{\partial A}\right|$ is calculated using the derivative of the ratio $\frac{u(x)}{v(x)} = \frac{u'v - v'u}{v^2}$ where $'$ denotes partial derivative with respect to $\phi_{tt}$. Development of the expression yields 
\begin{equation}
\left|\frac{\partial A}{\partial \phi_{tt}}\right| = 1+A^2,
\end{equation}
a quantity independent of both $\phi_{nt}$ and $\psi$. The probability density of the tangent can be obtained as 
\begin{equation}
    \begin{aligned}
        p(A) &=  \int \int p(A \mid \phi_{nt},\psi)  p(\phi_{nt}) p(\psi) d\phi_{nt} d\psi \\
        & =\frac{1}{\pi (1+ A^2)},
    \end{aligned}
\end{equation}
which follows a Cauchy distribution as we wished to prove. Note that the gaussian noise term with covariance $\mat{\tilde{\Sigma}} =  \frac{1- \mu^2}{2} \mat{I}$ is isotropic and does not depend on $\vec{c'}$. Thus, it does not change the distribution of $\varphi$.

Now let us deal with the scattered polar angle $\theta$. Noting that $\cos{(\theta)} = \frac{c_n}{\lVert \vec{c} \rVert}$, the fraction of kinetic energy in the normal direction is $ Z = \frac{c_n^2}{\lVert \vec{c} \rVert^2}=\cos^2\theta$. Therefore, the normal energy fraction distribution is $p(Z) = p(\theta) |\frac{d\theta}{dZ}| = 1$, i.e., the normal energy fraction is uniformly distributed on $[0,1]$ for cosine scattering. The normal energy is completely defined by matrix $\mat{M_{4D}}$ since the rotation imposed by $\mat{R_{4D}}$ does not change the normal velocity magnitude. Thus, squaring and adding the normal components of Eq.~\eqref{eq:scaling_matrix_app}, the normal energy is
\begin{equation}
    \begin{split}
        c_n^2 ={} & \mu^2 (c'^2_{n}\cos^2(\phi_{nt})
        + c'^2_{t1}\sin^2(\phi_{nt}) \\
        & - c'_{t1} c'_{n} \sin(2\phi_{nt}) \cos(\psi)).
    \end{split}
\end{equation}
We can then use $c'_{t1} = \lVert \vec{c'} \rVert \sin(\theta')$ and $c'_{n} = \lVert \vec{c'} \rVert \cos(\theta')$ and the fact that for $\mu_t = \mu_n = \mu$ the square of the scattered velocity magnitude is simply $\lVert \vec{c} \rVert^2 = \mu^2 \lVert \vec{c}' \rVert^2$. Then, the $\mu|\vec{c}'|$ terms cancel and development of the expression yields
\begin{equation}\label{eq:Z}
    Z = \frac{1}{2} \left[ 1 + \cos(2\phi_{nt}) \cos(2\theta') - \sin(2\phi_{nt}) \sin(2\theta') \cos(\psi) \right].
\end{equation}
We define the bracketed term as $W$, such that $Z = \frac{1}{2}(1 + W)$. For the polar angle to be cosine distributed, we need to show $Z \sim \mathcal{U}(0, 1)$ or, equivalently, $W \sim \mathcal{U}(-1, 1)$. Here we will compute again
\begin{equation}
    p(W \mid \phi_{nt}) = 2 p(\psi) \left|\frac{\partial \psi}{\partial W}\right|,
\end{equation}
where the factor two again comes from the existence of two roots. We calculate the Jacobian as
\begin{equation}
\left|\frac{\partial W}{\partial \psi}\right| = \sin(2\theta')\sin(2\phi_{nt})\left|\sin(\psi)\right|
\end{equation}
and express it as a function of $W$ as 
\begin{equation}
\left|\frac{\partial W}{\partial \psi}\right| = \sqrt{\sin^2(2\theta')\sin^2(2\phi_{nt})-(\cos(2\phi_{nt})\cos(2\theta') - W)^2}.
\end{equation}
The expression can be expanded by developing the square and using the identity $\cos^2(x) = 1 - \sin^2(x) $to obtain a single term dependent on $\phi_{nt}$ as
\begin{equation}
\left|\frac{\partial W}{\partial \psi}\right| = \sqrt{\sin^2(2\theta') (1-W^2) - (\cos(2\phi_{nt}) - W \cos(2\theta'))^2}.
\end{equation}
Therefore, the expression for $p(W)$ reads 
\begin{equation}\label{eq:pZ}
    \begin{aligned}
        p(W) & =  \int  p(W \mid \phi_{nt}) p(\phi_{nt})  d\phi_{nt} \\
        & = \int \frac{\sin(2\phi_{nt})d\phi_{nt}}{\pi \sqrt{\sin^2(2\theta') (1-W^2) - (\cos(2\phi_{nt}) - W \cos(2\theta'))^2}}.
    \end{aligned}
\end{equation}
Identifying $B = \sin(2\theta') \sqrt{1-W^2}$ and $u = \cos(2\phi_{nt}) - W \cos(2\theta')$, then $du = -2\sin(2\phi_{nt})d\phi_{nt}$ and Eq.~\eqref{eq:pZ} takes a standard arcsine integral form $\int \frac{du}{\sqrt{a^2 - u^2}} = \arcsin(\frac{u}{a}) + C$
\begin{equation}
    P(W) = \frac{1}{2\pi} \int_{-B}^B \frac{du}{\sqrt{B^2 - u^2}} = \frac{1}{2}.
\end{equation}
Thus, we have shown that $W \sim \mathcal{U}(-1, 1)$ and $Z \sim \mathcal{U}(0, 1)$, consistent with cosine scattering.

\bibliographystyle{ieeetr}
\bibliography{CCL_Paper} 

\end{document}